%% file: main_icomai.tex
\RequirePackage{fix-cm}
\PassOptionsToPackage{table}{xcolor}
\PassOptionsToPackage{hyphens}{url}
\PassOptionsToPackage{sort&compress}{natbib}
\documentclass[10pt]{fairmeta}
\newif\ifQueueSpecPreprint
\QueueSpecPreprinttrue
\input{style}
\input{paper_metadata}
\usepackage{multicol,needspace,wrapfig}
\setcitestyle{numbers,square,comma}
\titlespacing*{\section}{0pt}{13pt plus 3pt minus 2pt}{6pt plus 1pt}
\titlespacing*{\subsection}{0pt}{9pt plus 2pt minus 2pt}{4pt plus 1pt}

\title{\QueueSpecTitle}
\renewcommand{\titlelist}{{\fontsize{19.8}{23.5}\selectfont\sffamily\bfseries
\QueueSpecTitle}}
\renewcommand{\authorlist}{{\fontsize{10}{13}\selectfont
Zhengru~Fang$^{1,*}$, Xuanrui~Zhu$^{2,*}$, Yanan~Ma$^{3}$, Enqi~Zhao$^{2}$,
Chenghong~Bian$^{1}$, Yuanliang~Sun$^{4}$, Yuguang~Fang$^{3}$, and Jun~Zhang$^{1}$}}
\renewcommand{\affiliationlist}{{\fontsize{9}{11.5}\selectfont
$^{1}$\QueueSpecECE\\
$^{2}$\QueueSpecCE\\
$^{3}$\QueueSpecCS\\
$^{4}$\QueueSpecRayneo\\
$^{*}$Equal contribution.\\[2pt]
\QueueSpecECEEmails\quad\QueueSpecCEEmails\\
\QueueSpecCSEmails\quad\QueueSpecRayneoEmail}}
\hypersetup{pdftitle={\QueueSpecTitle},
pdfkeywords={smart glasses, edge-cloud collaboration, mobile edge computing, vision-language model agents, speculative execution, queueing theory},
pdfauthor={Zhengru Fang, Xuanrui Zhu, Yanan Ma, Enqi Zhao, Chenghong Bian, Yuanliang Sun, Yuguang Fang, Jun Zhang}}
\begin{document}
\abstract{\input{sections/00_abstract}}
\maketitle
\suppressfloats[t]
\input{sections/01_introduction}
\input{sections/02_related_work}

\input{sections/04_system_overview}
\input{sections/05_system_model}
\input{sections/06_analysis}
\input{sections/07_design}
\input{sections/08_implementation}
\input{sections/09_evaluation}

\input{sections/11_conclusion}

\FloatBarrier
\appendix
\input{sections/appendix_proofs}

\begingroup
\renewcommand{\bibsection}{}
\renewcommand{\bibfont}{\fontsize{9}{10.5}\selectfont}
\setlength{\bibsep}{2pt plus 0.5pt}
\setlength{\columnsep}{15pt}
\Urlmuskip=0mu plus 2mu
\begin{multicols}{2}[\section*{\refname}]
\bibliographystyle{IEEEtran}
\bibliography{refs}
\end{multicols}
\endgroup
\end{document}

%% file: style.tex
\usepackage[T1]{fontenc}
\usepackage[cmintegrals]{newtxmath}
\usepackage{newtxtext}
\usepackage{amsmath,mathtools}

\usepackage{amssymb}
\usepackage{ntheorem}
\ifQueueSpecPreprint
  
  \newenvironment{QueueSpecTeaser}{\begin{figure}[t]}{\end{figure}}
  \newcommand{\QueueSpecCompactFigureWidth}{0.52\linewidth}
\else
  \usepackage{cite}
  \newcommand{\QueueSpecCompactFigureWidth}{\columnwidth}
  \newenvironment{QueueSpecTeaser}{\begin{figure*}[!t]}{\end{figure*}}
\fi
\usepackage{graphicx}
\usepackage{booktabs}
\usepackage{tabularx}
\usepackage{multirow}
\usepackage{makecell}
\usepackage{threeparttable}
\usepackage{algorithm}
\usepackage{algpseudocode}
\ifQueueSpecPreprint\else
  \usepackage[caption=false,font=footnotesize,labelfont=sf,textfont=sf]{subfig}
\fi
\usepackage{xcolor}
\usepackage{tikz}
\usetikzlibrary{arrows.meta,backgrounds,calc,fit,positioning}
\definecolor{qblue}{HTML}{0F4D92}
\definecolor{qgreen}{HTML}{4C956C}
\definecolor{qred}{HTML}{B64342}
\definecolor{qorange}{HTML}{D98324}
\definecolor{qgray}{HTML}{707070}
\usepackage{url}
\ifQueueSpecPreprint\else
  \usepackage[hidelinks]{hyperref}
\fi

\graphicspath{{figures/}{figures/data/}{figures/diagrams/}{figs/}}
\theoremseparator{:}

\newtheorem{proposition}{Proposition}
\newtheorem{lemma}{Lemma}

\newtheorem{assumption}{Assumption}
\theoremstyle{nonumberplain}
\theorembodyfont{\normalfont}
\newtheorem{proof}{Proof}
\newcommand{\qedmark}{{\unskip\nobreak\hfil\penalty9999\hskip1em\hbox{}\nobreak\hfil$\blacksquare$\parfillskip=0pt\finalhyphendemerits=0\par}}
\newenvironment{proofof}[1]{\par\noindent\textbf{Proof of #1:}\enspace\ignorespaces}{\qedmark}
\usepackage{pifont}
\newcommand{\stepn}[1]{\ding{\numexpr181+#1\relax}}

\newcommand{\E}{\mathbb{E}}

\newcommand{\prob}{\mathbb{P}}
\newcommand{\safe}{\mathcal{A}_{\mathrm{safe}}}

\ifQueueSpecPreprint\else
  \usepackage{colortbl}
\fi
\newcommand{\featyes}{\tikz[baseline=-0.6ex]\fill (0,0) circle (2pt);}
\newcommand{\featno}{\tikz[baseline=-0.6ex]\draw (0,0) circle (2pt);}
\newcommand{\featpart}{\tikz[baseline=-0.6ex]{\draw (0,0) circle (2pt);\fill (0,-2pt) arc (-90:90:2pt) -- cycle;}}

%% file: paper_metadata.tex
\newcommand{\QueueSpecTitle}{Seeing Sooner: Speculative Action Execution in Edge-Cloud Collaboration for AI Glasses}
\newcommand{\QueueSpecECE}{Department of Electronic and Computer Engineering, The Hong Kong University of Science and Technology}
\newcommand{\QueueSpecCE}{Computer Engineering Program, The Hong Kong University of Science and Technology}
\newcommand{\QueueSpecCS}{Department of Computer Science, City University of Hong Kong}
\newcommand{\QueueSpecRayneo}{Rayneo Innovation Technology (Shenzhen) Co., Ltd.}
\newcommand{\QueueSpecECEEmails}{\{eezfang,eechbian,eejzhang\}@ust.hk}
\newcommand{\QueueSpecCEEmails}{\{xzhubu,ezhaoac\}@connect.ust.hk}
\newcommand{\QueueSpecCSEmails}{yananma8-c@my.cityu.edu.hk, my.fang@cityu.edu.hk}
\newcommand{\QueueSpecRayneoEmail}{sunyl@rayneo.com}

%% file: sections/00_abstract.tex
AI glasses are emerging as always-available personal assistants that answer questions about what the wearer sees, which typically requires low response latency. However, each query takes several turns between a cloud vision-language model (VLM) and edge perception tools, and waiting for cloud replies takes 73\% to 99\% of the latency. While existing speculative schemes run predicted tools early, they often neglect the delay that wrong predictions impose on other wearers sharing the edge and cloud. To address these challenges, we propose QueueSpec, a queue-aware speculative execution framework that runs likely tools on the edge while the cloud responds and pre-issues the next request when a tool finishes early. We price the waiting imposed on other wearers to derive a confidence threshold for each decision. We also establish conditions under which verification preserves the cloud-only answer distribution. Trace-driven experiments with eight wearers sharing a Jetson Orin NX show that QueueSpec reduces the mean latency by 43.5\% to 58.2\% relative to execution without speculation. With 28 wearers and a 20\% error injection probability, QueueSpec reduces mean latency by 6.9\% to 8.9\% relative to the fastest baseline on the two models tested. On a RayNeo X3 Pro testbed, the mean edge-to-answer latency falls from 13.23~s to 7.38~s. The system code will be made publicly available at \url{https://github.com/fangzr/QueueSpec}.

%% file: sections/01_introduction.tex
\section{Introduction}\label{sec:introduction}

\begin{QueueSpecTeaser}
\centering
\includegraphics[width=\textwidth]{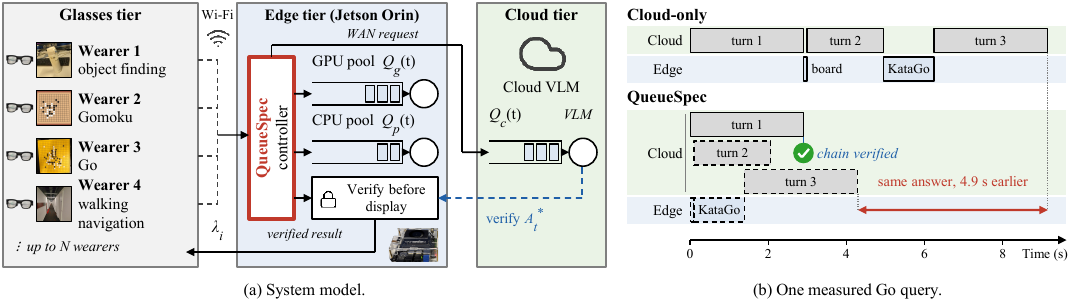}
\caption{\textbf{System model and the latency that QueueSpec hides.} (a) Wearer $i$ of $N$ sends $\lambda_i$ queries per second on average. At the dispatch of cloud turn $t$, the unfinished job counts $Q_g(t)$, $Q_p(t)$, and $Q_c(t)$ include jobs in service at the GPU pool, CPU pool, and cloud, respectively. The cloud returns action $A_t^\star$ over the wide-area network (WAN). Photos show our testbed and RayNeo X3 Pro frames, except the rendered Gomoku board. (b) In a trace replay of one GLM-5.3-Flash Go query, green and blue lanes show cloud and edge work, respectively. Dashed blocks mark speculation.}
\label{fig:teaser}
\end{QueueSpecTeaser}

AI glasses are becoming always-available assistants that see what the wearer sees~\cite{engel2023projectaria,grauman2022ego4d,yang2025egolife}. A key use is procedural task guidance, in which the assistant follows a task step by step and tells the wearer what to do next~\cite{wang2023holoassist,grauman2024egoexo4d}. Such guidance covers cooking~\cite{damen2022epic,lee2024egoper}, furniture and object assembly~\cite{sener2022assembly101}, first aid and other health procedures~\cite{grauman2024egoexo4d}, assembly-line work~\cite{schoonbeek2024industreal}, board games such as Go, object finding, and walking navigation for visually impaired people~\cite{yuan2025walkvlm}. Each step requires a vision-language model (VLM) that understands the scene and calls perception tools, such as object detection, depth estimation, or a game engine~\cite{huang2024vinci,yang2026egocopilot}. Guidance helps only when it arrives in time. The wearer waits for every step, and walking guidance is valid only while the scene stays the same. The glasses themselves, however, have only the power and thermal budget that a spectacle frame allows. As a result, they capture frames, run a lightweight trigger, and render or speak the answer, while the VLM runs on a nearby edge or in the cloud~\cite{khalaf2026firstlook,zhang2024smartglasses}.

In the deployment of Fig.~\ref{fig:teaser}(a), the cloud VLM acts as an agent that decides which tools to call, and a nearby edge server executes them. A Go query, for example, can take three cloud turns. The first requests a board reading, the second asks the Go engine to analyze the position, and the third returns a move. Each turn waits for a full round of cloud reasoning, and the edge stays idle in the meantime. We call this baseline cloud-only execution because the edge waits for the cloud to request each tool.

Fortunately, the next tool call of such an agent is often predictable from the task and the previous call. The edge can therefore run a likely tool while the cloud is still reasoning and, once the tool finishes, send the next cloud turn with its result before the current reply arrives. Prior agent systems speculate in this way~\cite{ye2026speculative,hua2025isp,guan2026dsp,sui2026paste,huang2025spagent,liu2026macro}, but they mainly serve one agent on dedicated resources. On AI glasses, however, several wearers in one space share the edge and the cloud. A wrong guess then occupies the GPU while another wearer waits for walking guidance, and a discarded cloud turn consumes tokens and can delay the requests of other wearers. Speculation thus shortens the wait of one wearer at the expense of the others, and this balance shifts with the load. These observations raise three research questions.

\begin{figure*}[!t]
\centering
\includegraphics[width=\textwidth]{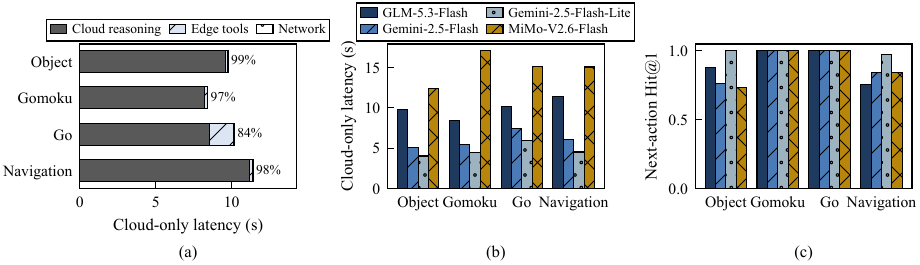}
\caption{\textbf{Measured latency and next-call predictability of VLM agents on AI glasses.} (a) Latency breakdown of cloud-only execution with GLM-5.3-Flash. The cloud reasoning bar measures time spent waiting for cloud replies, and edge tools use the Jetson Orin NX service times of Section~\ref{sec:impl-edge}. (b) Cloud-only latency per task for four VLMs. (c) Hit@1 is the fraction of held-out decisions for which the first prediction matches both the tool and its arguments.}
\label{fig:motivation}
\end{figure*}

\noindent\textbf{RQ1.} \emph{Which stages of a glasses query account for the wait, and how accurately can the edge predict the next tool call?}
We trace four production VLMs on four of these tasks, namely object finding, Gomoku, Go, and walking navigation, and replay their tool calls on a Jetson Orin NX. A query needs 2.9 cloud turns on average, and the mean ranges from 2.3 to 3.2 across models and tasks. Waiting for cloud replies accounts for 73\% to 99\% of latency across the four VLMs. Fig.~\ref{fig:motivation}(a) shows the breakdown for GLM-5.3-Flash. Across tasks and models, mean cloud-only latency ranges from 4.0~s to 17.1~s in Fig.~\ref{fig:motivation}(b). Edge tools take 0.07~s to 0.20~s per query except in Go, where the engine adds 1.4~s to 1.6~s. The edge could save seconds by starting the next cloud turn early if it can anticipate the tool call and obtain its result in time. Fig.~\ref{fig:motivation}(c) shows that a predictor using the task and the previous call identifies the next tool and its arguments on held-out queries for every board decision, 74\% to 100\% of object decisions, and 76\% to 98\% of navigation decisions.

\noindent\textbf{RQ2.} \emph{When do the latency savings from an early tool call or cloud turn justify its cost on shared resources?}
An early start pays off only when the expected time saved exceeds the cost of discarded work and the extra wait imposed on other requests. A longer wait for the current cloud reply gives the edge more time to finish a tool. Issuing another cloud turn, however, can add to the queue that caused the wait.

\noindent\textbf{RQ3.} \emph{How can the edge make these decisions online and ensure that only verified answers reach the wearer?}
We design QueueSpec to estimate the time left before the cloud replies, update its predictions as calls are confirmed, and decide separately whether to run a tool and whether to send its result to the cloud early. When the cloud specifies an action, the edge checks the tool name and arguments before reusing a speculative result. Fig.~\ref{fig:teaser}(b) shows one Go query. QueueSpec starts the board reader and Go engine during the first cloud turn and issues the next two turns as their inputs become available. The wearer receives the verified move 4.9~s earlier.

We evaluate QueueSpec on 1,268 recorded episodes across four cloud VLMs and replay on the Jetson all 3,697 tool calls recorded during trace collection, including those of the LLMCompiler baseline~\cite{kim2024llmcompiler}. In trace replay with eight wearers, QueueSpec reduces mean latency by 43.5\% to 58.2\% relative to cloud-only execution. With 28 wearers and prediction errors injected with 20\% probability, it reduces mean latency by 6.9\% to 8.9\% relative to Dynamic Speculative Agent Planning (DSP) on GLM-5.3-Flash and Gemini-2.5-Flash. Across 398 paired RayNeo X3 Pro queries, mean latency from frame receipt at the edge to the verified answer falls from 13.23~s with cloud-only execution to 7.38~s with QueueSpec, a 44.2\% reduction.

The main contributions are summarized as follows.
\begin{itemize}
\item For RQ1, we measure the latency of individual cloud turns and edge tools across four tasks and four VLMs. We characterize next-call predictability with an image-free predictor that runs in under 1~ms on the Jetson CPU.
\item For RQ2, we formulate the choice of which tools to run early and when to pre-issue the next cloud turn as a stochastic optimization problem that accounts for each query's latency, its wasted work, and the waiting it imposes on other queries. We use service-overlap credits and queue prices to derive separate confidence thresholds for tool launch and cloud pre-issue. At fixed service time and start delay, a longer overlap window cannot raise the launch threshold. With other inputs fixed, higher shared-cloud utilization cannot lower the pre-issue threshold.
\item For RQ3, we design an edge controller that estimates these thresholds online from calibrated predictions and queue measurements. Its verify-before-display mechanism releases an answer only after confirming the actions on which it depends. For repeatable tools and independently sampled cloud replies, our Lean proof shows when verifying the request chain preserves the cloud-only answer distribution.\footnote{The Lean proofs will be released at \url{https://github.com/fangzr/QueueSpec/tree/main/proofs/lean}.} In the per-pool model, low-priority speculation preserves fluid stability wherever the authoritative edge load is below one.
\item We evaluate QueueSpec against eight baseline configurations in a trace-driven simulator and test the same decision code on a Jetson Orin NX with held-out queries and frames captured with RayNeo X3 Pro glasses. In the 28-wearer ablation with a 20\% injection probability, enabling cloud-turn pre-issue reduces mean latency by 20.3\% to 22.7\% across the two models. Charging for queueing delay more than halves the GPU time spent on discarded branches in both cases.
\end{itemize}

Section~\ref{sec:related} reviews related work, and Section~\ref{sec:architecture} presents the architecture. Section~\ref{sec:model} formulates the admission problem, Section~\ref{sec:analysis} derives two admission rules from a local surrogate, and Section~\ref{sec:method} turns these rules into an online controller and analyzes it. Sections~\ref{sec:implementation} and~\ref{sec:evaluation} report the implementation and evaluation.

%% file: sections/02_related_work.tex
\section{Related Work}\label{sec:related}

QueueSpec connects work on AI-glasses assistants, edge offloading, agent speculation, and edge-cloud LLM inference, which we review in turn. Table~\ref{tab:related} compares representative work on tool speculation, turn pre-issue, shared-queue cost, verify-before-display, and wearable workloads.

\subsection{AI glasses and egocentric assistants}
Egocentric platforms and datasets such as Project Aria and EgoLife have made the wearer's view a practical input for assistants~\cite{engel2023projectaria,yang2025egolife}. EgoWitness~\cite{fang2026egowitness} tests whether a model can recognize the same object across first-person recordings and recall who last saw it. Recent systems run VLM assistants on wearables and phones, orchestrate perception and web tools for smart glasses, and compress egocentric memory under the glasses' energy budget~\cite{huang2024vinci,yang2026egocopilot,alam2026memolens,zhang2024smartglasses}. Fang \textit{et al.}~\cite{fang2026lifelong} survey how glasses use first-person sensing, personal memory, and feedback to assist a wearer over time. A measurement study characterizes multimodal application performance on XR and AI smart glasses~\cite{khalaf2026firstlook}. QueueSpec studies the latency of a multi-turn assistant when several wearers share the edge that executes their tool calls.

\subsection{Edge offloading for mobile AR}
Edge-assisted augmented reality offloads vision models from head-worn devices and schedules a shared edge GPU. AccuMO~\cite{kong2023accumo} schedules the offloading frequency of several AR tasks to maximize accuracy, ARISE~\cite{kong2024arise} coordinates multi-client offloading with batched inference to raise edge capacity, and REAL~\cite{mallik2026real} learns offloading decisions with reinforcement learning. FPSelector~\cite{zhu2025fpselector} selects offloading paths across edge nodes for mobile AR, and IFresher~\cite{cheng2025ifresher} allocates bandwidth among AR users that compete for one edge to keep their analytics fresh. Li \textit{et al.}~\cite{li2023delayaware} admit the deadline-constrained DNN inference requests of many users on a shared edge server by partitioning the models. However, these works generally treat each offloaded inference as an independent job. In contrast, QueueSpec schedules speculative jobs that exist only because an agent might need them, and uses queue prices to estimate their effect on other wearers.

\subsection{Speculative execution for LLM agents}
Speculative decoding verifies draft tokens with a target model~\cite{leviathan2023speculative,chen2023accelerating}, and several systems lift the idea from tokens to actions. Speculative Actions~\cite{ye2026speculative} predicts the next actions with a faster model and commits only on an exact match. Interactive Speculative Planning (ISP)~\cite{hua2025isp} lets an approximation agent run ahead while the target agent verifies each step, and Dynamic Speculative Agent Planning (DSP)~\cite{guan2026dsp} learns how many steps to speculate per state. PASTE~\cite{sui2026paste} mines tool-call patterns and admits confident calls within a speculative budget at low priority, SPAgent~\cite{huang2025spagent} admits search speculation greedily while the profiled gain at the current load stays positive, and Speculative Macro Commit~\cite{liu2026macro} pre-executes reliable multi-step tool chains. Agents can also learn to predict their own next call~\cite{ji2026speculate}, and non-speculative designs overlap tool calls with decoding or plan all calls up front~\cite{gim2024asynclm,xu2024conveyor,kim2024llmcompiler}. However, these methods mainly serve one agent on dedicated resources, and the load-aware ones generally condition on the instantaneous backlog or a fixed budget. A speculative tool call occupies the edge, whereas a pre-issued turn adds work to the cloud. QueueSpec prices these decisions separately and verifies each dependency before display.

\subsection{Edge-cloud collaborative LLM inference}
Edge-cloud speculative decoding places a draft model near the user and verifies its tokens with a cloud model, adapting the draft length to the channel or splitting the multimodal draft across edge servers~\cite{li2026flexspec,huang2026edgesd}. SLED~\cite{li2025sled} batches the verification of many edge drafters at a shared server, and on-device speculative decoding accelerates the local model itself~\cite{xu2025edgellm}. Beyond decoding, He \textit{et al.}~\cite{he2024llmoffloading} offload LLM inference requests between the edge and the cloud with an active-inference policy, and LSCI~\cite{xu2026lsci} caches small language models at the edge and routes each request to a small or a large model. However, these methods mainly shorten or place each model call. In contrast, QueueSpec overlaps edge tools with cloud reasoning and pre-issues the next turn. An edge draft model could therefore complement QueueSpec.

\input{tables/table01_related.tex}

%% file: tables/table01_related.tex
\begin{table*}[!t]
\centering
\caption{Positioning against representative work from 2023 to 2026. A filled dot means supported, a half-filled dot means partially supported, and a hollow dot means not supported.}
\label{tab:related}
\footnotesize
\setlength{\tabcolsep}{8pt}
\begin{tabular}{@{}lcccccc@{}}
\toprule
Work & Venue & \makecell{Tool\\speculation} & \makecell{Turn\\pre-issue} & \makecell{Shared-queue\\cost} & \makecell{Verify before\\display} & \makecell{Wearable\\workload} \\
\midrule
AccuMO~\cite{kong2023accumo}, ARISE~\cite{kong2024arise} & MobiCom/MobiSys & \featno & \featno & \featyes & \featno & \featyes \\
LLMCompiler~\cite{kim2024llmcompiler} & ICML'24 & \featno & \featno & \featno & \featno & \featno \\
ISP~\cite{hua2025isp} & ICLR'25 & \featyes & \featyes & \featno & \featyes & \featno \\
Speculative Actions~\cite{ye2026speculative} & ICLR'26 & \featyes & \featno & \featno & \featyes & \featno \\
DSP~\cite{guan2026dsp} & ICLR'26 & \featyes & \featpart & \featno & \featyes & \featno \\
PASTE~\cite{sui2026paste} & arXiv'26 & \featyes & \featno & \featpart & \featyes & \featno \\
SPAgent~\cite{huang2025spagent} & arXiv'25 & \featyes & \featno & \featpart & \featpart & \featno \\
Macro Commit~\cite{liu2026macro} & MLSP'26 & \featyes & \featno & \featno & \featpart & \featno \\
FlexSpec~\cite{li2026flexspec}, EdgeSD~\cite{huang2026edgesd} & TMC'26 & \featno & \featno & \featno & \featyes & \featpart \\
\textbf{QueueSpec} & This work & \featyes & \featyes & \featyes & \featyes & \featyes \\
\bottomrule
\end{tabular}
\end{table*}

%% file: sections/04_system_overview.tex
\section{System Overview and Display Safety}\label{sec:architecture}

\begin{figure*}[!t]
\centering
\includegraphics[width=\textwidth]{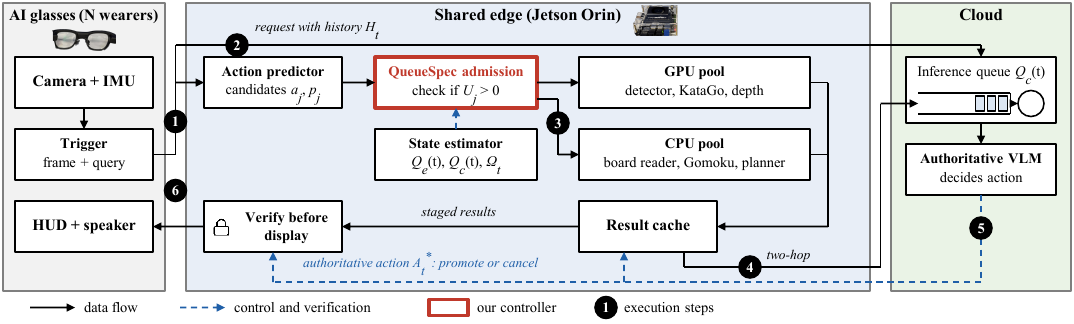}
\caption{\textbf{QueueSpec architecture across glasses, edge, and cloud.} \stepn{1} The glasses send a frame and a query. \stepn{2} The edge sends the query history $\mathcal H_t$ for turn $t$ to the cloud. \stepn{3} Admitted candidates run in the edge pools. \stepn{4} A finished branch may pre-issue the next cloud turn. \stepn{5} The edge checks staged results against the cloud's action $A_t^\star$. \stepn{6} Only the verified answer reaches the HUD.}
\label{fig:architecture}
\end{figure*}

\subsection{Three-tier deployment}\label{sec:tiers}
Fig.~\ref{fig:architecture} shows how QueueSpec serves a query across the glasses, edge, and cloud. A pair of glasses captures a frame and inertial measurement unit (IMU) readings when a trigger fires, attaches the wearer's query, and sends them to the edge over Wi-Fi. It shows the verified answer on the head-up display (HUD) and runs no neural network beyond the trigger. The edge is a Jetson Orin module that serves all wearers in one space, for example a home, a club room, or a shop floor. It hosts the perception and planning tools in a GPU pool and a CPU pool, the action predictor, the QueueSpec controller, a result cache, and the verify-before-display barrier. The cloud hosts the authoritative VLM behind the inference queue of a provider API or a self-hosted service. The cloud decides every action and every answer, while the edge only proposes and prepares.

The state estimator in Fig.~\ref{fig:architecture} tracks the unfinished GPU and CPU job counts $Q_e(t)=(Q_g(t),Q_p(t))$ at the dispatch of turn $t$. A self-hosted cloud also exposes its unfinished job count $Q_c(t)$, whereas a provider API exposes only response times. For each proposed call $a_j$, the launch score $U_j$ weighs the overlap available on a hit against wasted service and queueing delay on a miss, using the hit probability $p_j$. A hit can hide tool service during the window $\Omega_t$ from prediction readiness to the arrival of the current reply and give the next cloud turn a head start. In the online controller, a shortlisted safe or stageable call must have both a positive estimated score $\hat U_j$ and a calibrated hit probability $\tilde p_j$ at or above the confidence floor $\theta_{tj}$.

\subsection{Action classes on AI glasses}\label{sec:action-classes}
Because speculation runs actions before the cloud decides, we group actions by their effect on the wearer and the world. Read-only actions, such as detection, board recognition, engine analysis, and depth estimation, have no side effect and may run before verification. Stageable actions, such as rendering an overlay or synthesizing speech, may be prepared early but stay behind the barrier. In contrast, irreversible actions, such as showing a hint, speaking an instruction, triggering a haptic cue, or sending a message, act on the wearer and are never committed speculatively. Table~\ref{tab:actions} lists the tools of the four tasks with their executor pool and service time, which we measure by replaying all recorded calls of each tool one at a time with the same frames and arguments. The call counts in Table~\ref{tab:actions} also include the LLMCompiler traces and the episodes excluded in Section~\ref{sec:impl-data}.

\begin{table}[!t]
\centering
\caption{Edge tools of the four tasks. Mean and p95 are the mean and 95th percentile of per-call service time on a Jetson Orin NX 16~GB in MAXN\_SUPER mode.}
\label{tab:actions}
\footnotesize
\setlength{\tabcolsep}{2pt}
\begin{tabular}{@{}llcrrr@{}}
\toprule
Tool & Task & Pool & Calls & Mean (ms) & p95 (ms) \\
\midrule
\texttt{detect\_objects} & object, navigation & GPU & 631 & 37 & 45 \\
\texttt{estimate\_depth} & navigation & GPU & 719 & 175 & 199 \\
\texttt{go\_analyze} & Go & GPU & 466 & 1526 & 1791 \\
\texttt{read\_board} & Gomoku, Go & CPU & 938 & 76 & 91 \\
\texttt{gomoku\_best\_move} & Gomoku & CPU & 471 & 120 & 191 \\
\texttt{plan\_path} & navigation & CPU & 472 & $<$0.1 & $<$0.1 \\
\bottomrule
\end{tabular}
\end{table}

\input{tables/table02_notation.tex}

\subsection{Verify-before-display timeline}\label{sec:timeline}
When a query arrives, the edge forwards the frame and the transcript to the cloud and, in parallel, asks the predictor for candidate tool calls. Admitted candidates then enter the edge pools at low priority. When the cloud reply and its predecessors are ready for verification, the edge compares its canonical signature, the tool name and its normalized arguments, with each speculative branch. A match promotes the branch and reuses its result, and the edge discards every other branch. Moreover, if a live speculative branch finishes before that turn is verified, QueueSpec may pre-issue the next cloud turn with that result attached. With a canonical transcript and the same tool result from the same input and state, a matching branch produces the same next-turn request as cloud-only execution. Its reply can be committed once the preceding actions are verified. The edge releases the answer to the glasses only after the final cloud turn. Section~\ref{sec:model} turns this timeline into a queueing model and an optimization problem.

%% file: tables/table02_notation.tex
\newcommand{\QueueSpecNotationFirst}{%
$N,\lambda,\nu$ & wearers, queries per second, and authoritative decisions per second \\
$Q_c(t),Q_r(t)$ & unfinished jobs at the cloud and at edge pool $r$ when turn $t$ is issued \\
$\Lambda_r,\nu_c$ & authoritative jobs per second at pool $r$ and cloud turns per second \\
$m_r,m_c$ & servers of pool $r$ and replicas of a self-hosted cloud \\
$\rho_r^{\rm a},\rho_c$ & authoritative load of pool $r$ and cloud utilization \\
$S_{tj},S_c$ & service time of branch $j$ and inference time of a cloud turn \\
$T_{c,t},T_{s,t}$ & time from the dispatch of turn $t$ to its reply or to its predictions \\
$\Omega_t,B_{tj}$ & overlap window and start delay of branch $j$ \\
$\mathcal C_t,\mathcal K_t$ & candidate set and launched set \\
$x_{tj},y_{tj},\chi_{tj}$ & launch decision, pre-issue decision, and eligibility at completion \\
}
\newcommand{\QueueSpecNotationSecond}{%
$p_j,\hat p_j,\tilde p_j$ & hit probability, predictor prior, and calibrated estimate \\
$G_{tj}^+,G_{tj}^-$ & service done before verification on a hit and consumed on a miss \\
$H_j^+,g_j^-$ & service overlap and head-start credit on a hit, and mean wasted service on a miss \\
$\Gamma_j^-,\Gamma_c$ & queue prices of a wrong branch and a wrong pre-issued turn \\
$\mathcal L_j^-,\mathcal L^{(2)}_{tj}$ & resource costs assigned to a wrong launch and a wrong pre-issue \\
$U_j,U^{(2)}_{tj}$ & local launch and pre-issue scores \\
$p_j^\star,p^{(2)\star}$ & break-even confidences for launch and pre-issue \\
$R_{tj},\hat R_{tj}$ & realized and predicted head start for turn $t+1$ \\
$n^{\rm tok}_{t+1},\hat n^{\rm tok}_{t+1}$ & actual and predicted token counts of turn $t+1$ \\
$\kappa_q,\kappa_w,\kappa_c$ & weights of imposed waiting, wasted service, and discarded tokens \\
$K_{\max},\mathcal B_t$ & width limit and edge service budget per turn \\
}
\begin{table}[t]
\centering
\caption{Main notation.}
\label{tab:notation}
\footnotesize
\setlength{\tabcolsep}{3pt}
\ifQueueSpecPreprint
  \begin{minipage}[t]{0.485\linewidth}
    \vspace{0pt}
    \begin{tabularx}{\linewidth}{@{}l>{\raggedright\arraybackslash}X@{}}
      \toprule
      Symbol & Meaning \\
      \midrule
      \QueueSpecNotationFirst
      \bottomrule
    \end{tabularx}
  \end{minipage}\hfill
  \begin{minipage}[t]{0.485\linewidth}
    \vspace{0pt}
    \begin{tabularx}{\linewidth}{@{}l>{\raggedright\arraybackslash}X@{}}
      \toprule
      Symbol & Meaning \\
      \midrule
      \QueueSpecNotationSecond
      \bottomrule
    \end{tabularx}
  \end{minipage}
\else
  \begin{tabularx}{\columnwidth}{@{}l>{\raggedright\arraybackslash}X@{}}
    \toprule
    Symbol & Meaning \\
    \midrule
    \QueueSpecNotationFirst
    \QueueSpecNotationSecond
    \bottomrule
  \end{tabularx}
\fi
\end{table}

%% file: sections/05_system_model.tex
\section{System Model and Problem Formulation}\label{sec:model}

This section formalizes RQ2 as the control problem $\mathcal P_1$.
A queueing model of the wearers, edge, and cloud accounts for useful
overlap, wasted work, and delays to other jobs when the edge launches
predicted tools or pre-issues the next cloud turn.

\subsection{Workload and queues}
Consider $N$ wearers who share one edge and a cloud VLM, as in
Fig.~\ref{fig:teaser}(a). We model the queries of wearer $i$ as an
independent Poisson process with rate $\lambda_i$. For a query drawn from the aggregate arrival stream, let $n$ be its
number of authoritative cloud turns. The edge then sees
authoritative decisions, one per turn, at the rate
\begin{equation}
 \nu=\lambda\bar n,\qquad \lambda=\sum_{i=1}^{N}\lambda_i,\quad \bar n=\E[n],
 \label{eq:arrival-rate}
\end{equation}
where $\E$ denotes expectation and $\prob$ denotes probability. The rates
$\lambda_i$ differ across wearers, because walking wearers query more often
than Go and Gomoku players.
Table~\ref{tab:notation} lists the main notation.

Index each query's turn positions by $t$. A pre-issued turn carries a
tentative transcript until verification. At dispatch, the model state is
\begin{equation}
 X_t=(\mathcal H_t,Q_c(t),Q_1(t),\ldots,Q_M(t)),
 \label{eq:state-vector}
\end{equation}
where $\mathcal H_t$ is the transcript before turn $t$ and $Q_r(t)$ counts the
unfinished jobs at resource $r$, including jobs in service. Here $r$ ranges over
the cloud $c$ and the $M$ edge pools $1,\ldots,M$. Edge pool $r$ has $m_r$
identical servers. Fig.~\ref{fig:teaser}(a) writes $Q_g(t)$ and $Q_p(t)$ for the
GPU and CPU pools of our edge, and Fig.~\ref{fig:architecture} groups them as
$Q_e(t)$.

Each pool gives authoritative jobs requested by the cloud priority over
speculative jobs running predicted actions. Service is non-preemptive and
first-come-first-served (FCFS) within each class. Let $\Lambda_r$ count all authoritative calls to pool $r$ per
second, including calls satisfied by speculation, and let $S_r$ be the full
service time a call would require without speculation. Similarly, let $\nu_c$ be the rate of all cloud
turns, including pre-issued ones, and $S_c$ a turn's inference service demand. The
authoritative load of pool $r$ and the utilization of a self-hosted cloud with
$m_c$ replicas are
\begin{equation}
 \rho_r^{\rm a}=\frac{\Lambda_r\E[S_r]}{m_r},\qquad
 \rho_c=\frac{\nu_c\E[S_c]}{m_c}.
 \label{eq:utilization}
\end{equation}
A provider API hides $Q_c(t)$, so the edge uses a response-time estimate for
its decisions there. A self-hosted service feeds its replicas from a shared FCFS queue. In both cases, let $T_{c,t}$ be
the time from the dispatch of turn $t$ to the arrival of its reply at the edge,
which covers both edge-cloud transfers, any cloud wait, and inference. Queueing
models increasingly describe such inference
services~\cite{inoue2021gpu,mitzenmacher2025queueing,dai2025throughput}, and we
use them to price the extra turns that pre-issue sends. In contrast, the
Wi-Fi transfers between the glasses and the edge are the same under every
policy, so the decisions below do not depend on them.

\subsection{Speculative decisions and their effects}
At turn $t$, the edge predictor proposes a candidate set $\mathcal C_t$ of tool
calls, and the cloud later returns the authoritative action $A_t^\star$. Each
candidate $j$ fixes a tool and its canonical arguments, so $A_t^\star=j$ denotes
an exact match, and at most one candidate matches. Let
$p_j=\prob(A_t^\star=j\mid X_t)$ be the hit probability of candidate $j$.
QueueSpec makes two binary decisions in each turn. The launch decision
$x_{tj}\in\{0,1\}$ runs candidate $j$ as a speculative job once its prediction
is ready, and $\mathcal K_t=\{j:x_{tj}=1\}$ is the launched set. The pre-issue
decision $y_{tj}\in\{0,1\}$ sends turn $t+1$ with the result of branch $j$
attached when this branch finishes while still eligible.

For the single-turn credits below, suppose all preceding turns have been confirmed, so the current reply can be verified on arrival. Let $T_{s,t}$ be the time at which predictions are ready, measured from the
dispatch of turn $t$. Speculative work can then overlap the cloud turn only
during the window
\begin{equation}
 \Omega_t=\left[T_{c,t}-T_{s,t}\right]^+,
 \label{eq:window}
\end{equation}
where $[\cdot]^+=\max\{\cdot,0\}$. A launched branch $j$ waits $B_{tj}$ in its pool
before service starts and requires the service time $S_{tj}$. Set $B_{tj}=+\infty$
if the queued branch is canceled before it starts. When the reply
arrives, the edge promotes a matching branch to an authoritative job, or reuses
its result if it has finished, and removes the other branches that are still
queued. A wrong branch already in service cannot be interrupted, so it runs to
completion and its result is discarded. Hence the service that branch $j$
completes before verification on a hit and the service that it consumes on a
miss are
\begin{equation}
 \left\{\begin{aligned}
 G_{tj}^+&=\min\{S_{tj},(\Omega_t-B_{tj})^+\},\\
 G_{tj}^-&=S_{tj}\mathbf 1\{B_{tj}<\Omega_t\},
 \end{aligned}\right.
 \label{eq:overlap-consumed-work}
\end{equation}
where $\mathbf 1\{E\}$ equals one if event $E$ occurs and zero otherwise.
For example, if verification is 2~s away and the GPU stays busy for
1.2~s, a 1.5~s Go analysis provides 0.8~s of useful work by verification on a hit and wastes
the full 1.5~s on a miss.

Only safe or stageable actions may be launched, and a staged side effect stays
behind the verify-before-display barrier of Section~\ref{sec:timeline}. The
launched set must satisfy
\begin{equation}
 \left\{\begin{aligned}
 &\mathcal K_t\subseteq\mathcal C_t\cap\safe,\qquad |\mathcal K_t|\leq K_{\max},\\
 &\textstyle\sum_{j\in\mathcal K_t}\widehat S_{tj}\leq\mathcal B_t,
 \end{aligned}\right.
 \label{eq:safety-budget}
\end{equation}
where $\safe$ is the set of safe and stageable actions, $K_{\max}$ caps the
number of branches, $\widehat S_{tj}$ is the service that admission reserves
for branch $j$, and $\mathcal B_t$ is the edge service available to speculation
in turn $t$. A deployment with only a width limit sets $\mathcal B_t=+\infty$,
as our evaluation does.

Pre-issue extends speculation to the next cloud turn. Let $f_{tj}$ be the time
at which branch $j$ finishes, measured from the dispatch of turn $t$, with
$f_{tj}=+\infty$ if it never finishes or is never launched. If
$f_{tj}<T_{c,t}$, the result of $j$ already fixes the request of turn $t+1$ for
the case that $j$ is correct, and sending this request early gives it the head
start
\begin{equation}
 R_{tj}=\left[T_{c,t}-f_{tj}\right]^+ .
 \label{eq:twohop-saving}
\end{equation}
If $j$ is correct, the pre-issued request equals the cloud-only request, and
the edge can commit its reply after turn $t$ is verified. When early dispatch leaves the next turn's response duration unchanged, a
correct pre-issue hides $\min\{R_{tj},T_{c,t+1}\}$ of that duration. If $j$
is wrong, the edge discards the request
together with its $n_{t+1}^{\rm tok}$ tokens. Applied at every turn, pre-issue
pipelines the agent loop, because the next turn can be in flight before the
current one is verified.

\subsection{Problem formulation}\label{sec:problem}
An admission policy $\Pi$ chooses $x_{tj}$ at launch and $y_{tj}$ at branch completion. The eligibility indicator $\chi_{tj}$ is one if the branch finishes while valid, turn $t$ is unverified, and this query has no valid request for turn $t+1$. Otherwise it is zero.

For a tagged query, hold the other queries' authoritative release times and
service demands fixed. Its reference latency $T$ runs from capture to
verified display with its own policy active and the other queries executing
only authoritative work. This includes any delay when its own wrong branch occupies a server it needs.
For the queue cost $C_{\rm queue}$, fix the other queries' job releases,
service demands, and decisions under $\Pi$. For each of their authoritative
edge calls and cloud turns, take its wait with the tagged query's speculation
enabled minus its wait with speculation disabled for that query. Sum these
differences over the affected jobs.
Let $C_{\rm waste}$ be
the edge service consumed by wrong branches and $C_{\rm cloud}$ the tokens of
discarded pre-issued turns. The nonnegative weights $\kappa_q$ and $\kappa_w$
are dimensionless, and $\kappa_c\geq0$ is measured in seconds per token. QueueSpec targets the
problem
\begin{equation}
 \begin{aligned}
 \mathcal P_1:\ \min_{\Pi}\ \ &J(\Pi)=\E[T]+\kappa_q\E[C_{\rm queue}]\\
 &\qquad\qquad+\kappa_w\E[C_{\rm waste}]+\kappa_c\E[C_{\rm cloud}]\\
 \mathrm{s.t.}\ \ &\mathrm{C1}:\ \Pi\text{ satisfies the resource load conditions},\\
 &\mathrm{C2}:\ \text{(\ref{eq:safety-budget}) holds in every turn},\\
 &\mathrm{C3}:\ y_{tj}\leq x_{tj}\chi_{tj},\\
 &\mathrm{C4}:\ x_{tj}\text{ and }y_{tj}\text{ are non-anticipative}.
 \end{aligned}
 \label{eq:objective}
\end{equation}
C1 requires fluid stability of the authoritative workload at each edge pool
and, for a self-hosted cloud, offered load $\rho_c<1$. Proposition~\ref{prop:stability}
gives a sufficient edge load condition under the reference arrivals.
C2 enforces safety, width, and budget. C3 tests eligibility even if a
reply is already buffered while awaiting an earlier turn. C4 uses only the
information available at each decision. With $\kappa_q=1$, a second of waiting imposed on another query
has the same weight as a second of the tagged query's own latency.

Solving $\mathcal P_1$ exactly is impractical. First, both decisions precede
verification of $A_t^\star$, so their gains and costs are uncertain. Second,
each launch changes the queues seen by later turns and other wearers.
Its cost depends on future decisions, with transcripts and queue backlogs
in the state. Third, pre-issue must wait for branch completion, making this
a two-stage problem. Section~\ref{sec:analysis} combines queue prices at the
current load with useful overlap to derive local admission rules.
Section~\ref{sec:method} estimates their inputs online and analyzes the controller.

%% file: sections/06_analysis.tex
\section{Problem Decomposition and Admission Rules}\label{sec:analysis}

This section answers RQ2 with a local surrogate for $\mathcal P_1$.
Lemma~\ref{lem:decomposition} bounds the cloud time a finished branch can hide.
We use this credit and the queue prices to derive separate launch and pre-issue thresholds,
then select a launch width.

\subsection{Reference model and queue prices}
The analysis prices a single turn whose predecessors are confirmed, so its reply can be verified on arrival. The queue prices use the following stationary reference.

\begin{assumption}[Reference queues]\label{as:queues}
Each edge pool receives an exogenous Poisson stream of authoritative jobs.
The cloud price uses a reference FCFS replica with Poisson turn arrivals at rate $\nu_c/m_c$.
Within each reference queue, service times are i.i.d., independent of arrivals,
and have finite second moments. Edge pools follow the discipline of Section~\ref{sec:model}.
\end{assumption}

\begin{assumption}[Frozen workload]\label{as:frozen}
When one decision is evaluated, all other decisions and arrivals, as well as
the order of the other jobs, stay fixed.
\end{assumption}

To price blocking, insert one speculative job into an idle single-server
edge pool serving authoritative background traffic. Draw its service from the distribution
of $G_{tj}^-$ conditional on a miss and $X_t$, independently of future
background arrivals and their service demands. Compare the workloads with and without this job under
the same arrivals. Their gap starts at the inserted service time and drains
at unit rate during idle time of the unperturbed queue, giving an area of
half the squared service time on this clock. Each unit of idle time spans
$1/(1-\rho_r^{\rm a})$ units of elapsed time on average, including intervening
busy periods~\cite{shortle2018fundamentals}. Weighting the expected area in
elapsed time by the background arrival rate $\Lambda_r$ gives the edge price
\begin{equation}
 \Gamma_j^-=\frac{\Lambda_r\E[(G_{tj}^-)^2\mid X_t,A_t^\star\neq j]}{2(1-\rho_r^{\rm a})},\qquad \rho_r^{\rm a}<1.
 \label{eq:marginal-congestion}
\end{equation}
This price uses full authoritative demands and non-preemptive priority~\cite{he2023priority}.
For the shared cloud, we price a wrong pre-issue at the reference replica.
Differentiating its M/G/1 mean waiting time~\cite{shortle2018fundamentals} with respect to the
arrival rate and weighting by the per-replica rate gives
\begin{equation}
 \Gamma_c=\frac{\nu_c}{m_c}\,\frac{\E[S_c^2]}{2(1-\rho_c)^2},\qquad \rho_c<1.
 \label{eq:cloud-externality}
\end{equation}
A provider API hides its queue, so we set $\Gamma_c=0$ there and charge only
the discarded tokens.

\subsection{Decomposition into per-decision subproblems}
Under Assumption~\ref{as:frozen}, the launch score credits the service a
candidate completes during the current cloud turn, given its place in the launch order. On a miss it charges for consumed service and the extra waiting of background jobs. At branch completion, the predicted token
demand $\hat n_{t+1}^{\rm tok}$ is the mean for the task and next turn index.
Define
\begin{equation}
 \left\{\begin{aligned}
 H_j&=\E[G_{tj}^+\mid X_t,A_t^\star=j],\\
 g_j^-&=\E[G_{tj}^-\mid X_t,A_t^\star\neq j],\\
 \mathcal L_j^-&=\kappa_wg_j^-+\kappa_q\Gamma_j^-,\quad
 \mathcal L^{(2)}_{tj}=\kappa_c\hat n_{t+1}^{\rm tok}+\kappa_q\Gamma_c,
 \end{aligned}\right.
 \label{eq:decision-terms}
\end{equation}
as the mean service overlap on a hit, the mean wasted service on a miss,
and the corresponding resource costs for a wrong launch and a wrong pre-issue, all in seconds.
At launch, let $\bar R_j=\E[R_{tj}\mid X_t,A_t^\star=j]$ be the mean
head start on a hit. At completion, the controller retains the launch confidence
and predicts the head start $\hat R_{tj}$. The two scores are
\begin{equation}
 \left\{\begin{aligned}
 U^{(2)}_{tj}&=p_j\hat R_{tj}-(1-p_j)\mathcal L^{(2)}_{tj},\\
 U_j&=p_jH_j^+-(1-p_j)\mathcal L_j^-,\qquad H_j^+=H_j+\bar R_j,
 \end{aligned}\right.
 \label{eq:utility}
\end{equation}
where the hit credit $H_j^+$ reduces to $H_j$ when pre-issue is disabled.
A probability-weighted contribution from an impossible outcome is zero.

\begin{lemma}[Cloud response time hidden by pre-issue]\label{lem:decomposition}
Suppose the predecessors of turn $t$ are confirmed and early dispatch leaves
the next turn's response duration unchanged. On an eligible hit, pre-issuing at branch
completion makes the next reply usable $\min\{R_{tj},T_{c,t+1}\}$ earlier
than sending at verification. Given $X_t$, the expected time hidden by
pre-issuing through branch $j$ is at most $p_j\bar R_j$.
\end{lemma}
\begin{proof}
Refer to Appendix~\ref{app:decomposition}.\qedmark
\end{proof}

The launch score credits each candidate with its potential head start on a hit.
At completion the pre-issue score compares sending the next turn with waiting.
These choices define the local subproblems
\begin{equation}
 \left\{\begin{aligned}
 \mathcal P_2:&\ \max_{\mathcal K_t}\ \textstyle\sum_{j\in\mathcal K_t}U_j\ \ \mathrm{s.t.}\ (\ref{eq:safety-budget}),\\
 \mathcal P_3:&\ \max_{y_{tj}\in\{0,1\}}\ y_{tj}U^{(2)}_{tj}\ \ \mathrm{s.t.}\ \mathrm{C3},
 \end{aligned}\right.
 \label{eq:subproblems}
\end{equation}
In $\mathcal P_2$, earlier launches in a pool determine the start delay of
later candidates. In $\mathcal P_3$, the controller checks the completed
branch's score if it has the highest confidence among live branches.

\subsection{Pre-issue rule}
When the controller considers such a branch $j$ in turn $t$, its edge service
is already spent. For
$\hat R_{tj}+\mathcal L^{(2)}_{tj}>0$, the solution of $\mathcal P_3$ sends
turn $t+1$ when
\begin{equation}
 p_j>p^{(2)\star}=\frac{\mathcal L^{(2)}_{tj}}{\hat R_{tj}+\mathcal L^{(2)}_{tj}},
 \label{eq:twohop-threshold}
\end{equation}
and otherwise waits for verification. When both head start and loss are zero, set $p^{(2)\star}=1$ so the controller waits.

\begin{proposition}[Pre-issue threshold]\label{prop:twohop}
Fix the token estimate and cloud service distribution. The threshold
$p^{(2)\star}$ is nondecreasing in cloud utilization $\rho_c$ at fixed head
start and nonincreasing in the head start estimate $\hat R_{tj}$ at fixed loss. On a self-hosted cloud with $\kappa_q>0$, $p^{(2)\star}\to1$ as
$\rho_c\to1$ for every fixed $\hat R_{tj}$.
\end{proposition}
\begin{proof}
Refer to Appendix~\ref{app:twohop}.\qedmark
\end{proof}

\subsection{Launch rule and launch width}
Consider $\mathcal P_2$ with a single feasible candidate $j$. Launching it
has a positive score if and only if its hit probability
exceeds the break-even confidence
\begin{equation}
 p_j>p_j^\star=\frac{\mathcal L_j^-}{H_j^++\mathcal L_j^-},
 \label{eq:probability-threshold}
\end{equation}
with the convention $p_j^\star=1$ when $H_j^+=0$. At fixed hit credit, a greater loss cannot lower the threshold. At fixed loss, greater hit credit cannot raise it. For example, a wrong
Go analysis wastes GPU time, which $g_j^-$ counts, and delays the depth
estimation of a walking wearer that arrives while it runs, which $\Gamma_j^-$
counts.

\begin{proposition}[Load response of the launch rule]\label{prop:threshold}
Evaluate (\ref{eq:probability-threshold}) at a deterministic service time,
start delay, and window. Holding the other inputs fixed, $p_j^\star$ is nonincreasing in the window
$\Omega_t$ and nondecreasing in the start delay $B_{tj}$ and in the
authoritative load $\rho_r^{\rm a}$.
\end{proposition}
\begin{proof}
Refer to Appendix~\ref{app:threshold}.\qedmark
\end{proof}

With edge costs and start delay fixed, a longer cloud wait can lower the
launch threshold by extending $\Omega_t$. At a fixed predicted head start,
higher self-hosted cloud utilization can raise the pre-issue threshold by
Proposition~\ref{prop:twohop}. An
early tool call uses edge capacity while the cloud is busy, whereas an early
cloud request competes for the capacity that causes the wait, so QueueSpec can
keep a tool result and still wait to send it. Speculative decoding for LLM
serving shows the same load dependence at the token level, where speculation
that helps at low load hurts at high load~\cite{liu2025turbospec,huang2025adaspec}.

Index candidates by decreasing confidence, $p_1\geq p_2\geq\cdots$.
The utility $U_k$ of candidate $k$ accounts for the delay imposed by
candidates $1,\ldots,k-1$ already launched in its pool. Let $K_f$ be the length of the longest prefix satisfying (\ref{eq:safety-budget}).
For fixed estimates, define the launch surrogate relative to no launch,
with $\widetilde J(0)=0$, by
\begin{equation}
 \widetilde J(K)=\widetilde J(0)-\sum_{k=1}^{K}U_k,\qquad 0\leq K\leq K_f.
 \label{eq:prefix-objective}
\end{equation}

\begin{proposition}[Optimal surrogate prefix]\label{prop:finite-width}
If the incremental scores $U_k$ are nonincreasing in $k$, then
$\widetilde J(K)$ is unimodal on the feasible confidence-ordered prefixes.
Its smallest minimizing width is
\begin{equation}
 K^\star=\max\left(\{1\leq K\leq K_f:U_K>0\}\cup\{0\}\right).
 \label{eq:finite-width}
\end{equation}
\end{proposition}
\begin{proof}
Refer to Appendix~\ref{app:width}.\qedmark
\end{proof}

The scores are nonincreasing when the weighted hit credit $p_kH_k^+$
falls or stays constant and the weighted miss cost $(1-p_k)\mathcal L_k^-$
rises or stays constant with rank. This holds, for example, for candidates
with equal deterministic service times that can all start in the same pool
within a fixed window. For heterogeneous pools
and a finite budget $\mathcal B_t$, $\mathcal P_2$ becomes a small 0-1
selection problem. Section~\ref{sec:method} uses a greedy scan to obtain a
feasible selection.

%% file: sections/07_design.tex
\section{QueueSpec Online Controller and Its Guarantees}\label{sec:method}

This section answers RQ3. In Fig.~\ref{fig:architecture}, M1 and M2 estimate the probabilities, windows, and prices for the rules of Section~\ref{sec:analysis}. M3 selects launches for $\mathcal P_2$, M4 decides pre-issue for $\mathcal P_3$, and M5 verifies the results. We analyze display equivalence, authoritative workload stability, sensitivity to calibration error, and decision cost.

\subsection{M1: Edge action predictor}
In step \stepn{1}, the predictor returns candidate calls $a_j$ with query-specific arguments and template priors $\hat p_j$. Given task $z$ and the previous template $a^-$ on the branch transcript, the prior for successor $a$ is
\begin{equation}
 \hat p(a\mid z,a^-)=\frac{n^{\rm tr}(z,a^-,a)+\alpha}{\sum_{a'\in\mathcal A_{z,a^-}}n^{\rm tr}(z,a^-,a')+\alpha|\mathcal A_{z,a^-}|},
 \label{eq:pattern-prior}
\end{equation}
where $n^{\rm tr}(z,a^-,a)$ counts training transitions and $\alpha$ is the pseudocount per observed successor in $\mathcal A_{z,a^-}$. This set includes a final answer whenever observed. Only tool calls enter admission, and an empty set yields no candidates. At verification, each tool candidate considered contributes a trial to its calibration cell $\sigma=(z,a^-,k)$ for prior rank $k$. From the trial count $n_\sigma$ and match count $n_\sigma^+$, the calibrated probability is
\begin{equation}
 \tilde p_j=\frac{n_\sigma^++\beta\,\hat p_j}{n_\sigma+\beta},
 \label{eq:online-calibration}
\end{equation}
where $\beta$ is the prior weight in pseudo-observations. The image-free predictor runs in well under a millisecond on the Jetson CPU. A learned speculator~\cite{ji2026speculate} can replace it directly.

\subsection{M2: Queue and window estimator}
For each pool $r$, M2 tracks the running and queued work, an exponentially smoothed rate $\hat\Lambda_r$ of authoritative jobs, and the fraction of server time spent on authoritative and speculative jobs. Capping this busy fraction at 0.95 gives the edge utilization estimate $\hat\rho_r$ in (\ref{eq:onehop-terms}). Training traces give the mean response time $\hat T_{c,t}$ for the current task and turn index. For a self-hosted cloud, M2 estimates the total turn arrival rate $\nu_c$ and caps the measured utilization at 0.97. It uses $1.2\hat T_{c,t+1}^2$ as a proxy for the service-time second moment $\E[S_c^2]$, since the traces measure response times including transfers and waiting.

\subsection{M3: Launch admission}
At admission time $\tau$, M3 estimates the start delay $\hat B_j$ from pool $r$'s backlog and the mean service time $\bar S_j$ from tool profiles. It subtracts elapsed time since dispatch $\tau_{\rm send}$ from the predicted response duration, giving the remaining window $\hat\Omega=[\hat T_{c,t}-(\tau-\tau_{\rm send})]^+$. The plug-in estimates are
\begin{equation}
 \left\{\begin{aligned}
 \hat H_j^+&=\min\{\bar S_j,(\hat\Omega-\hat B_j)^+\}+\mathbf 1_{\rm 2hop}(\hat\Omega-\hat B_j-\bar S_j)^+,\\
 \hat g_j^-&=\bar S_j\,\mathbf 1\{\hat B_j<\hat\Omega\},\qquad
 \hat\Gamma_j^-=\frac{\hat\Lambda_r\bar S_j^2}{2(1-\hat\rho_r)},
 \end{aligned}\right.
 \label{eq:onehop-terms}
\end{equation}
where $\mathbf 1_{\rm 2hop}$ enables head-start credit. With pre-issue enabled, the two terms of $\hat H_j^+$ sum to $(\hat\Omega-\hat B_j)^+$. M3 uses the single-server price in (\ref{eq:marginal-congestion}) for both pools, substituting the squared mean service time and the capped total busy fraction.

The shortlist $\mathcal C_t$ holds up to $K_{\max}$ candidates with the highest priors. M3 scans them by decreasing calibrated probability $\tilde p_j$. It launches candidate $j$ when the utility $\hat U_j$, obtained from (\ref{eq:utility}) with $\tilde p_j$ and the terms in (\ref{eq:onehop-terms}), is positive and $\tilde p_j\geq\theta_{tj}$, where
\begin{equation}
 \theta_{tj}=\theta_0+\theta_e\min\{3,Q_r^{\rm w}(\tau)\}
 \label{eq:backlog-confidence-floor}
\end{equation}
is the confidence floor. It starts at $\theta_0$ and rises by $\theta_e$ for each of the first three waiting jobs in the queue of length $Q_r^{\rm w}(\tau)$. Each launch adds $\bar S_j$ to its pool's backlog, delaying later candidates there. The scan can still admit a lower-ranked call in an idle pool. Algorithm~\ref{alg:queuespec} uses the evaluated budget $\mathcal B_t=+\infty$. A finite budget would reserve $\widehat S_{tj}$ per launch.

\subsection{M4: Pre-issue}
At branch completion, M4 subtracts elapsed time $f_{tj}$ from the predicted reply time to give the head start $\hat R_{tj}=[\hat T_{c,t}-f_{tj}]^+$. A reply buffered behind an unverified ancestor can leave the branch eligible under C3. When the predicted window has elapsed, the score gives zero head-start credit and M4 waits. M4 estimates next-turn tokens $\hat n^{\rm tok}_{t+1}$ from training traces for the task and turn index. In step \stepn{4}, M4 pre-issues for an eligible branch if its confidence $\tilde p_j$ is highest among live branches and exceeds $p^{(2)\star}$ in (\ref{eq:twohop-threshold}). Along a tentative chain, M4 uses each branch's local confidence and M5 verifies the ancestors in order, as in Fig.~\ref{fig:teaser}(b).

\subsection{M5: Verify-before-display runtime}
Speculative jobs run below authoritative jobs in each pool. In step \stepn{5}, the runtime checks each call against the cloud's canonical action. It promotes a queued match, waits for a running match, and reuses a finished match. It removes the other queued calls and charges running misses as waste when they finish. Each pre-issued request carries its branch's tentative transcript. Verification commits replies in turn order. A rejected branch invalidates its descendants and incurs the token cost of discarded requests. Step \stepn{6} displays the answer only after the final turn.

\begin{algorithm}[t]
\caption{QueueSpec per cloud turn $t$ of one wearer}
\label{alg:queuespec}
\begin{algorithmic}[1]
\Require query state, up to $K_{\max}$ calls and priors $\{(a_j,\hat p_j)\}$ from (\ref{eq:pattern-prior}), pool and cloud estimates
\State On dispatch of turn $t$, record its send time $\tau_{\rm send}$
\State Estimate each call's match probability $\tilde p_j$ with (\ref{eq:online-calibration})
\For{each safe or stageable $j\in\mathcal C_t$ in decreasing $\tilde p_j$}
  \State Compute $\hat U_j$ from (\ref{eq:utility}) and (\ref{eq:onehop-terms}) and the floor $\theta_{tj}$ from (\ref{eq:backlog-confidence-floor})
  \If{$\hat U_j>0$ and $\tilde p_j\geq\theta_{tj}$}
    \State Enqueue $a_j$ at speculative priority
    \State Add the mean service time $\bar S_j$ to the pool's queued work estimate
  \EndIf
\EndFor
\State \textbf{on} live branch $j$ done while turn $t$ is unverified:
\State \quad \textbf{if} $j$ has the highest live confidence, turn $t+1$ has no valid request for this query, and $\tilde p_j>p^{(2)\star}$ \textbf{then} pre-issue turn $t+1$ with its result
\State \textbf{on} authoritative action $A_t^\star$:
\State \quad Update the trial and hit counts $n_\sigma,n_\sigma^+$ for each candidate considered
\State \quad Promote or reuse the matching branch, and remove the queued others
\State \quad Invalidate requests descended from a rejected branch
\State \quad Run $A_t^\star$ on a miss. When its result is ready, reuse its valid request for $t+1$ or send one
\State Release the answer to the glasses after the final turn
\end{algorithmic}
\end{algorithm}

\subsection{Guarantees and complexity}\label{sec:guarantees}
We first state when speculation preserves the distribution of the displayed answer.

\begin{proposition}[Display equivalence]\label{prop:lossless}
Start both executions with the same query, frame, transcript, and tool state.
Suppose verification matches canonical actions and arguments, which the
transcript records together with each tool result.
Tools give identical results and state updates for the same frame, arguments,
and state. Matching branches read that state and isolate their updates until
verification. Given its payload, a request is retained according to its
verified ancestry, independently of its own reply content and response time.
Suppose each cloud request returns a valid action or answer sampled independently
from the distribution for its payload. Then the executions can be coupled so that
the request committed at each turn equals the cloud-only request. The displayed
answers have the same distribution and coincide under deterministic cloud replies.
\end{proposition}
\begin{proof}
Refer to Appendix~\ref{app:lossless}.\qedmark
\end{proof}

\begin{proposition}[Authoritative edge workload]\label{prop:stability}
Fix an edge pool $r$ with the exogenous authoritative arrivals of Assumption~\ref{as:queues} and a finite turn arrival rate. The same service-time assumptions cover speculative calls, including those on mispredicted branches. Under the width cap and low-priority service, $\rho_r^{\rm a}<1$ ensures fluid stability at every prediction error rate. From finite initial pool work, the authoritative fluid workload reaches zero in finite time and stays there.
\end{proposition}
\begin{proof}
Refer to Appendix~\ref{app:stability}.\qedmark
\end{proof}

If speculative and authoritative jobs shared one FCFS queue, wrong branches ahead of an authoritative job would delay it, as Section~\ref{sec:eval-ablation} illustrates. On a self-hosted cloud, pre-issued turns share the FCFS queue with all other turns. For a fixed predicted head start and positive queue weight, Proposition~\ref{prop:twohop} gives a threshold approaching one as the reference utilization approaches one. M2 caps measured cloud utilization at 0.97. Section~\ref{sec:eval-cloud} measures the decline in pre-issue under this online rule.

The cell estimate $\tilde p_j$ pools verified predictions, while the hit probability $p_j$ conditions on $X_t$. Fix the reference credit $H_j^+$ and loss $\mathcal L_j^-$ in (\ref{eq:utility}). The launch score is affine in the probability, so for any error tolerance $\zeta_j\geq0$, whenever $|\tilde p_j-p_j|\leq\zeta_j$,
\begin{equation}
 \left\{\begin{aligned}
 |U_j(\tilde p_j)-U_j(p_j)|&\leq\zeta_j(H_j^++\mathcal L_j^-),\\
 \tilde p_j>p_j^\star+\zeta_j\ &\Longrightarrow\ U_j(p_j)>0.
 \end{aligned}\right.
 \label{eq:calibration-robustness}
\end{equation}
The error includes both estimation within the calibration cell and variation across its states. M3 uses the backlog-dependent floor $\theta_{tj}$ for online admission.

Finally, solving $\mathcal P_1$ exactly is impractical because its state includes transcripts and queue backlogs, and with variable candidate width and a finite budget, even one turn of $\mathcal P_2$ contains the 0-1 knapsack problem as a special case. Given the queue and service estimates, M3 sorts at most $K_{\max}$ candidates in $O(K_{\max}\log K_{\max})$ time and scores each in $O(1)$ time. M4 compares the live confidences on each completion before evaluating its threshold in $O(1)$ time. For a turn with one shortlist, these confidence comparisons take $O(K_{\max}^2)$ time in total.

All models use the weights $\kappa_w=0.05$ for wasted edge service and $\kappa_q=0.2$ for imposed waiting. The token weight $\kappa_c=0.0005$~s/token charges 0.5~s per thousand discarded tokens. The floor uses $\theta_0=0.05$ and $\theta_e=0.1$, the calibration prior carries $\beta=4$ pseudo-observations, and the predictor keeps up to $K_{\max}=3$ candidates.

%% file: sections/08_implementation.tex
\section{Implementation and Testbed}\label{sec:implementation}

To evaluate our design, we combine real cloud VLM traces, tool service times measured on a Jetson Orin NX edge, and a trace-driven simulator of the shared edge. In addition, a deployment with RayNeo X3 Pro glasses and the same Jetson validates the end-to-end live runtime.

\subsection{Cloud agent}\label{sec:impl-cloud}
The authoritative agent follows a ReAct-style loop~\cite{yao2023react}. Each request contains a system prompt that lists the six edge tools of Table~\ref{tab:actions}, the wearer's question, and the frame as a 768-pixel JPEG of 60~KB to 100~KB. The model replies with one JSON tool call or a final answer of at most 25 words. Tool results return as text in the next turn, and an episode ends after the answer or five turns. We use OpenAI-compatible endpoints and set the temperature to zero for all four VLMs. We access GLM-5.3-Flash~\cite{zai2026glm53flash} and MiMo-V2.6-Flash~\cite{xiaomi2026mimo26flash} through Tencent Cloud TokenHub, and Gemini-2.5-Flash~\cite{deepmind2025geminiflash} and Gemini-2.5-Flash-Lite~\cite{deepmind2025geminiflashlite} through the Gemini API. The client records the wall time, tokens, action, and canonical signature of every turn. For the LLMCompiler baseline~\cite{kim2024llmcompiler}, a second prompt asks the model to plan all tool calls in the first turn, after which the tools run and one final turn answers.

\subsection{Edge tools and on-device profiles}\label{sec:impl-edge}
Object detection uses YOLO11s~\cite{jocher2024yolo11}, depth estimation uses Depth-Anything-V2-Small~\cite{yang2024depthanythingv2}, board recognition rectifies the board with OpenCV and classifies every intersection, the Gomoku engine is a depth-two threat search, the Go engine is KataGo~v1.18.2~\cite{wu2019katago} with an 18-block network and 400 visits, and the walking planner maps sector depths and detections to a direction. During trace collection the tools ran on a GPU server, so that the cloud model received real tool results. To obtain edge service times, we replay all 3,697 recorded tool calls on a Jetson Orin NX 16~GB module in its MAXN\_SUPER power mode with JetPack~6.2. These calls comprise 2,366 from the 1,268 episodes kept in Section~\ref{sec:impl-data}, 1,308 from the LLMCompiler traces, and 23 from 12 MiMo-V2.6-Flash episodes with unparseable calls. The kept episodes therefore average 1.87 tool calls and 2.87 cloud turns. Each episode is replayed in its recorded order with the same frame and arguments, one call at a time, so that stateful tools such as the Go engine see the same edge state as in the trace. The neural models run in PyTorch without TensorRT, KataGo runs with its CUDA backend, and the KataGo cache is cleared before every episode so that a board replayed for several cloud models is never served from the cache. Table~\ref{tab:actions} lists the measured service times, and the simulator uses the measured time of each call. We compare the first 600 characters of each JSON-serialized tool result between the server and the Jetson. They match on every board-reading and Gomoku call, 98\% of depth calls, and 91\% of detection calls. Replay uses the Jetson timing of every call. During the replay, the module draws 16.6~W on average and 22.8~W at the 95th percentile. Finally, a sensitivity study scales every service time from 0.5 to 4 times the measured value to cover faster and slower edge modules.

\subsection{Task data}\label{sec:impl-data}
Each task has 80 queries. Gomoku and Go use rendered images of 15$\times$15 and 19$\times$19 boards on a table, with random legal positions, perspective, and lighting variation, so the exact board and the side to move are known. Object finding uses COCO val2017 frames~\cite{lin2014coco}, and each query names one small object present in the frame. Walking navigation uses real first-person frames from two corridor walks in a university building, recorded with RayNeo X3 Pro glasses at 1920$\times$1440 pixels and 30~frames per second. One walk follows the correct route and the other takes wrong turns that are later corrected. We take the sharpest frame of every 3~s window, drop frames that show a person, the blurriest quarter, and near-duplicates, and sample 80 frames at regular intervals within each walk, in proportion to the number retained. Each navigation query asks whether the way ahead is clear and which way to walk. Navigation IDs follow walk and capture time, with the correct route first. For each model we exclude traces with errors, unparseable calls, or no final answer. Within each task, the first half of the remaining IDs trains the predictor and sets the cloud-window prior, and the rest drive the simulator.

The live evaluation also uses frames captured with RayNeo X3 Pro glasses. A wearer photographed a physical 19-line Go board and cluttered desks and shelves at 4032$\times$3024 pixels, and we store the photos at 1920 pixels on the long side. For photographs, these runs use a reader that locates the yellow board surface, fits a homography to the grid intersections, and finds stones as round blobs that differ from the nearby surface. It accepts 48 of 60 board photos and rejects those in which the board leaves the frame or its grid is too blurred to fit. For this photo set, we assign Black to move when the stone counts are equal and White to move when there is one extra black stone. We exclude the one accepted photo outside these two cases. The remaining 47 photos cover about 20 positions. Among 36 photo pairs within capture groups, the reconstructed boards agree up to rotation or reflection in 33 pairs and differ at two intersections in the other three. The object set contains 56 photos after we remove one that shows a bystander, and each query asks for one of seven everyday objects. Only the water bottle is among the 80 COCO classes of the detector, so the queries about the other six objects measure latency only.

\subsection{Trace-driven multi-wearer simulator}\label{sec:impl-sim}
The simulator is event-driven. Each wearer is assigned one task and issues queries as a Poisson process, with walking wearers querying four times as often as the others. The edge has one GPU worker and two CPU workers with non-preemptive priority queues, and the glasses reach it over 50~Mb/s Wi-Fi with a 5~ms round trip. A contention test on the Jetson supports this edge model. Specifically, when detection and depth estimation loop concurrently in two processes, their combined throughput is 1.15 times that of serial execution, so the GPU behaves almost as one server and a single GPU worker is slightly conservative. Moreover, two processes running the Gomoku engine leave the detection latency unchanged at 28.9~ms, so this CPU engine does not slow detection. Each query replays a fixed sequence of authoritative actions from a held-out trace, using recorded API response times for cloud turns and Jetson measurements for tool service times. We model the provider API with unlimited parallelism. For the simulated shared cloud, the recorded response times serve as service-time estimates for $m_c$ replicas. Speculative branches, verification, promotion, cancellation, and pre-issued turns follow Section~\ref{sec:method} for QueueSpec and the respective rules for each baseline. Because every committed action comes from the same trace, every method shows the same answers as cloud-only execution, except LLMCompiler, which runs its own traces. The predictor uses a smoothing pseudocount of $\alpha=0.5$. Each run resets the calibration counts and weights the newest authoritative arrival-rate sample by 0.1. We run each configuration for 1800~s with five seeds and report completed queries arriving after the initial 10\% of simulated time.

\subsection{Live runtime}\label{sec:impl-live}
The live runtime runs on the Jetson and reuses the decision code of the simulator, so its admission, verification, promotion, and cancellation rules are exactly the ones evaluated in Section~\ref{sec:evaluation}. It replaces replayed latencies with real cloud requests and real tool executions, with GPU tools on one worker thread and CPU tools in two worker processes. The transcript records each tool call by its canonical name and normalized arguments. A matching branch can therefore supply the same next-turn request as cloud-only execution. For every answer, the runtime checks that each committed turn was sent with exactly the transcript of the committed turns before it. Queries arrive from emulated wearers that replay held-out queries, or from glasses clients over HTTP.

\subsection{RayNeo X3 Pro testbed}\label{sec:impl-physical}
\begin{figure}[!t]
\centering
\includegraphics[width=\QueueSpecCompactFigureWidth]{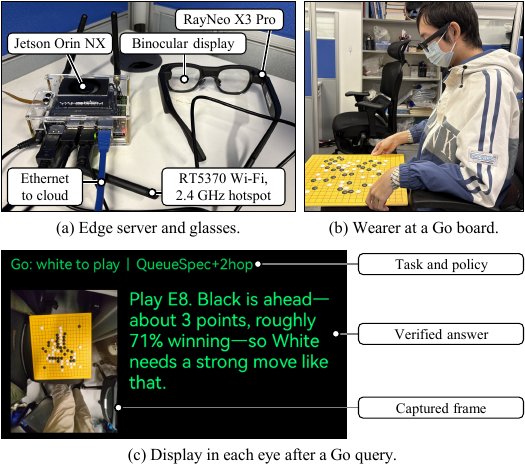}
\caption{\textbf{RayNeo X3 Pro testbed.} (a) The Jetson Orin NX hosts the hotspot and the edge runtime. (b) A wearer asks for the next Go move. (c) Each eye shows the task, the captured frame, and the verified answer.}
\label{fig:testbed}
\end{figure}
The testbed in Fig.~\ref{fig:testbed}(a) uses RayNeo X3 Pro glasses~\cite{rayneox3pro} as the device tier and the profiled Jetson Orin NX 16~GB module as the edge. Fig.~\ref{fig:testbed}(b) shows a wearer asking for the next move at a Go board. An Android client on the glasses captures a 1920$\times$1440-pixel JPEG frame with the front camera when a query is triggered, sends it with the query to the edge over a 2.4~GHz 802.11n hotspot hosted by the Jetson, and shows the verified answer next to the captured frame on both eye displays, as shown in Fig.~\ref{fig:testbed}(c). The client holds a low-latency Wi-Fi lock while it runs, because the power-save mode of the glasses delays packets from the Jetson until the radio wakes. With the lock, the mean round-trip time from the Jetson to the glasses falls from 44~ms to 3.6~ms, and over 30 uploads of 0.56~MB, the size of a query, the 90th percentile upload time falls from 0.91~s to 0.39~s. The Jetson runs the same tools as in the profile, the QueueSpec controller, and the event logger behind an HTTP endpoint, and it calls the same cloud APIs over Ethernet. Additional wearers are emulated by replaying frames captured with the same glasses to the same Jetson, so that the edge and the cloud carry the load of a shared space.

%% file: sections/09_evaluation.tex
\section{Evaluation}\label{sec:evaluation}

With the above implementation, we evaluate whether QueueSpec shortens the wait of AI-glasses wearers, how it behaves when many wearers share the edge, and what it costs when predictions fail or the cloud is shared. After the setup, we report the main comparison, scaling, robustness, shared-cloud behavior, and ablations, and finally run the live runtime on the Jetson with trace queries and on the RayNeo X3 Pro testbed.

\subsection{Setup}\label{sec:eval-setup}
\textit{Workload.} The default configuration has eight wearers on one Jetson Orin NX edge, two per task, a provider cloud API, and the setup of Section~\ref{sec:impl-sim}. Non-walking wearers ask a question every 20~s on average and walking wearers every 5~s.

\textit{Metrics.} Wearer-visible latency runs from query capture on the glasses to answer display on the HUD. Mean and p95 give the mean and 95th percentile of query latency in seconds. Turn is the mean latency of a committed cloud turn in seconds. GPU measures edge GPU seconds spent on discarded speculative jobs per minute of operation. Tok.\ counts all cloud tokens per query, and Waste counts the subset spent on discarded pre-issued turns. Eq.\ is the percentage of completed answers whose committed request chain passes the transcript check of Section~\ref{sec:impl-live}. Section~\ref{sec:eval-real} reports edge-side and wearer-visible latency separately for the glasses testbed.

\textit{Baselines.} We compare eight configurations of methods published from 2023 to 2026, counting the top-1 and top-3 variants of Speculative Actions separately. In controlled replay, all methods except LLMCompiler commit the same recorded actions and answer. To isolate the admission decision, we implement the decision rule of each method in a common runtime with the same predictor, verification, and cancellation mechanisms.
\begin{itemize}
\item Speculative Actions~\cite{ye2026speculative} launches the top-1 or top-3 candidates at the priority of authoritative jobs.
\item ISP~\cite{hua2025isp} launches the top-1 candidate and always pre-issues the next turn.
\item DSP~\cite{guan2026dsp} learns, per task and turn, a speculation depth of zero, one, or two hops from the training traces.
\item PASTE~\cite{sui2026paste} admits candidates with confidence above 0.35 within a budget of two speculative jobs per pool at low priority.
\item SPAgent~\cite{huang2025spagent} admits up to three candidates while the profiled gain at the current backlog stays positive, serves them shortest first, and drops stale ones.
\item Macro Commit~\cite{liu2026macro} pre-executes the next tool of a reliable macro, with every step still checked by the cloud.
\item LLMCompiler~\cite{kim2024llmcompiler} replays its own plan-then-execute traces, which we collected for GLM-5.3-Flash and Gemini-2.5-Flash only.
\end{itemize}

\subsection{Pipelining cloud turns hides most of the waiting}\label{sec:eval-main}
For each model and load in Table~\ref{tab:main}, bold and underline mark the lowest and second lowest means, ties included. With 8 wearers, QueueSpec reduces the mean latency of cloud-only execution by 47.6\% for GLM-5.3-Flash, 51.5\% for Gemini-2.5-Flash, 58.2\% for Gemini-2.5-Flash-Lite, and 43.5\% for MiMo-V2.6-Flash. LLMCompiler, which removes turns by planning all calls up front, reduces mean latency by 32.2\% for GLM-5.3-Flash and 25.0\% for Gemini-2.5-Flash. Speculative Actions, PASTE, SPAgent, Macro Commit, and QueueSpec one-hop start edge tools early. Their next cloud request still waits for the current reply. In the four GLM tasks in Fig.~\ref{fig:motivation}(a), waiting for cloud replies accounts for most of the query latency. Among the methods that pre-issue cloud turns, QueueSpec has the lowest mean latency for GLM-5.3-Flash, Gemini-2.5-Flash-Lite, and MiMo-V2.6-Flash, and it ties with ISP at 2.99~s for Gemini-2.5-Flash. On GLM-5.3-Flash, both top-1 and top-3 speculation take 10.37~s, and top-3 spends 2.26~s of GPU time per minute on discarded jobs.

\input{tables/table04_main.tex}

\begin{figure*}[!t]
\centering
\includegraphics[width=\textwidth]{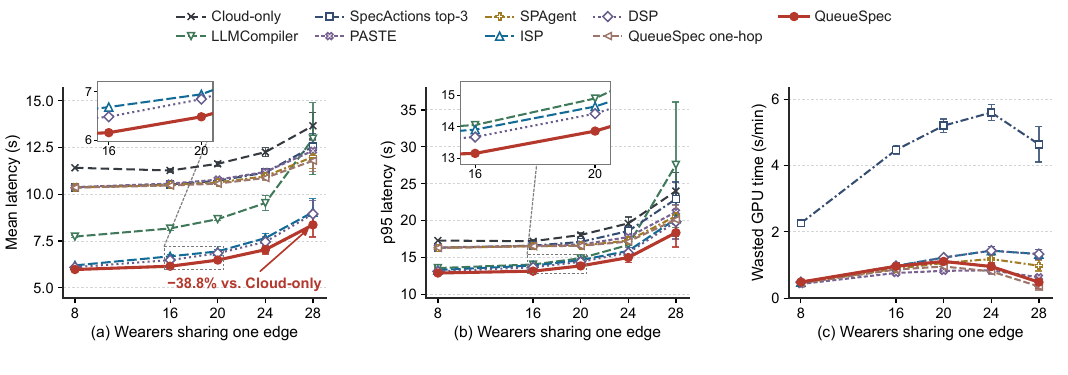}
\caption{\textbf{GLM-5.3-Flash with 8 to 28 wearers on one Jetson Orin NX.} Insets enlarge mean and p95 latency at 16 and 20 wearers. Where shown, error bars give one standard deviation over five seeds.}
\label{fig:scaling}
\end{figure*}

\subsection{Queue awareness pays off as wearers are added}\label{sec:eval-scaling}
We vary the number of wearers sharing one Jetson. The measured service times put cloud-only execution at an edge GPU utilization of about one quarter with 8 wearers and 0.71 to 0.82 with 28 wearers, spent mostly in the Go engine and in depth estimation for walking wearers. At 16, 20, and 24 wearers, QueueSpec lowers mean latency by 5.1\% to 5.6\% relative to DSP, the faster of the two pre-issue baselines. With 28 wearers, Fig.~\ref{fig:scaling}(a) shows that QueueSpec lowers GLM-5.3-Flash mean latency from 13.67~s to 8.37~s relative to cloud-only, a 38.8\% reduction. Relative to DSP at this load, the reduction in mean latency is 6.5\% for GLM-5.3-Flash, 2.8\% for Gemini-2.5-Flash, 3.1\% for Gemini-2.5-Flash-Lite, and 6.0\% for MiMo-V2.6-Flash. In Fig.~\ref{fig:scaling}(b), the GLM-5.3-Flash 95th percentile falls from 19.85~s with DSP to 18.37~s with QueueSpec. Mispredictions cost little edge time in this workload, because the Go engine, which takes the largest share of GPU time, is always predicted correctly, and a mispredicted detection or depth call takes only 37~ms to 175~ms on the Jetson. At 28 wearers, Fig.~\ref{fig:scaling}(c) shows that Speculative Actions top-3 wastes 4.64~s of GPU time per minute on GLM-5.3-Flash, compared with 0.48~s for QueueSpec. With 28 wearers and MiMo-V2.6-Flash, Speculative Actions top-3 takes 17.32~s against 16.33~s for cloud-only.

\subsection{Online calibration limits the cost of overconfident predictions}\label{sec:eval-noise}
\begin{figure*}[!t]
\centering
\includegraphics[width=\textwidth]{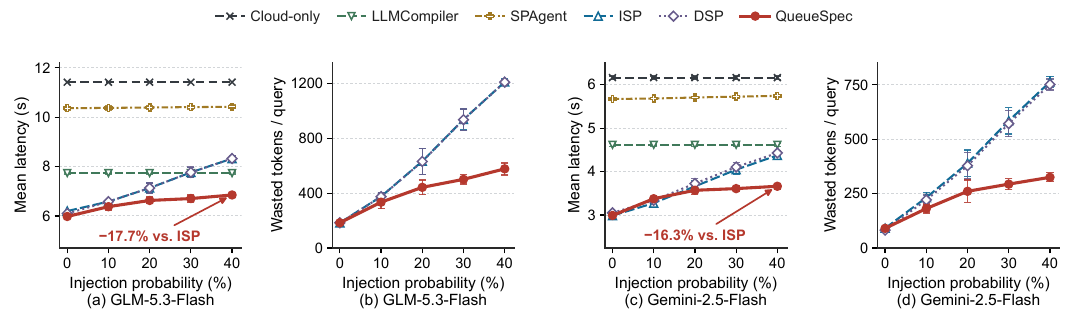}
\caption{\textbf{Injected prediction errors with eight wearers.} (a, c) Mean latency, with reductions relative to ISP at $\epsilon=0.4$. (b, d) Discarded tokens per query. Where shown, error bars give one standard deviation over five seeds.}
\label{fig:noise}
\end{figure*}

When a tool ranks first and the task has another tool template, we replace the first template with probability $\epsilon$, which we call the injection probability. The replacement uses the query arguments and inherits the original confidence. The original top choice moves to second place at half its confidence. ISP and DSP continue to pre-issue turns at the reported confidence, so both spend more tokens on discarded turns as the injection probability rises. QueueSpec uses verified outcomes to update each candidate's calibrated hit probability $\tilde p_j$ in (\ref{eq:online-calibration}). At an injection probability of $\epsilon=0.4$, Fig.~\ref{fig:noise}(a) and (c) show that QueueSpec reduces mean latency relative to ISP by 17.7\% for GLM-5.3-Flash and 16.3\% for Gemini-2.5-Flash. Fig.~\ref{fig:noise}(b) and (d) show the corresponding reductions in tokens spent on discarded turns, 52.3\% and 57.4\%, respectively. From $\epsilon=0.2$ onward, QueueSpec has lower mean latency than both ISP and DSP for both models, and at $\epsilon=0.1$ it stays within 3.1\% of ISP. LLMCompiler does not use the predictor. With GLM, QueueSpec stays faster than LLMCompiler across the sweep, while ISP and DSP take longer than LLMCompiler at $\epsilon=0.4$.

\newcommand{\QueueSpecCloudPlot}{%
\centering
\includegraphics[width=\linewidth]{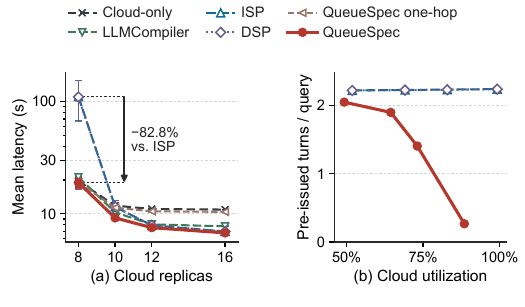}
\caption{\textbf{Simulated shared cloud using GLM-5.3-Flash latency traces, eight wearers, and a 20\% injection probability.} (a) Mean latency by replica count on a log scale. (b) Pre-issued turns per query by measured cloud utilization.}
\label{fig:cloud}
}
\ifQueueSpecPreprint
  \Needspace{0.32\textheight}
\fi
\subsection{A shared cloud reverses the value of pre-issue}\label{sec:eval-cloud}
\ifQueueSpecPreprint
  \begin{wrapfigure}{r}{0.47\linewidth}
    \QueueSpecCloudPlot
  \end{wrapfigure}
\fi
In Fig.~\ref{fig:cloud}(a), we simulate a shared cloud with $m_c$ replicas at an injection probability of 0.2 to examine the load dependence in Proposition~\ref{prop:twohop}. With 16 replicas and a cloud-only utilization of 0.44, pre-issue is cheap, and QueueSpec takes 6.8~s against 7.0~s for ISP and DSP. With fewer replicas, discarded turns compete for capacity with other wearers' requests. With 10 replicas, ISP and DSP take 11.5~s, close to the 11.8~s of cloud-only execution, while QueueSpec takes 9.2~s. With 8 replicas, ISP and DSP reach about 99\% cloud utilization and take about 110~s, or 5.6 times the cloud-only mean of 19.55~s. QueueSpec takes 18.96~s, 82.8\% less than ISP. Fig.~\ref{fig:cloud}(b) shows why. As its measured cloud utilization rises from 0.49 to 0.88, QueueSpec reduces the number of pre-issued turns from 2.05 to 0.27 per query. ISP and DSP continue to pre-issue about 2.2 turns per query.

\ifQueueSpecPreprint
  \WFclear
\else
  \begin{figure}[!t]
    \QueueSpecCloudPlot
  \end{figure}
\fi

\subsection{Edge speed and ablation}\label{sec:eval-ablation}
We scale every measured service time to emulate other edge modules, with eight wearers and GLM-5.3-Flash. An edge twice as fast as the Orin NX leaves the advantage to turn pipelining, and QueueSpec, ISP, and DSP all take 5.5~s against 10.6~s for cloud-only. With an edge twice as slow, QueueSpec takes 6.93~s against 6.95~s for ISP and 6.98~s for DSP. At four times the measured service time, the Go engine and navigation depth estimates keep the GPU 95\% to 98\% busy, and mean latency ranges from 59~s to 108~s across methods.

In Table~\ref{tab:ablation}, we remove one mechanism at a time with 28 wearers and an injection probability of 0.2, where a crowded edge meets prediction errors. Removing two-hop pre-issue raises mean latency the most, from 9.73~s to 12.58~s for GLM and from 6.47~s to 8.12~s for Gemini. Removing online calibration raises mean latency by 2.9\% to 4.0\% and wasted tokens by 37\% to 40\%. Removing the queue price raises wasted GPU time from 2.5 to 5.3~s per minute for GLM and from 2.2 to 4.7~s per minute for Gemini. Removing the confidence floor raises wasted GPU time from 2.5 to 3.5~s per minute for GLM and from 2.2 to 2.8~s per minute for Gemini. Serving speculative and authoritative jobs at the same priority raises mean latency by 1.0\% for GLM and 2.9\% for Gemini relative to full QueueSpec. Wasted GPU time rises from 2.5 to 3.7~s per minute for GLM and from 2.2 to 2.9~s per minute for Gemini. Relative to DSP, the full system reduces mean latency by 8.9\% for GLM and 6.9\% for Gemini, and 95th percentile latency by 11.8\% and 5.7\%, respectively.

\input{tables/table05_ablation.tex}

\subsection{Request equivalence and replay answer quality}\label{sec:eval-quality}
In replay, speculative methods commit the recorded authoritative actions and therefore reproduce the recorded cloud-only answer. In live runs, the runtime checks the committed requests covered by Proposition~\ref{prop:lossless}, because a provider can return different text for the same request. In contrast, LLMCompiler changes the interaction itself. For object finding, its answers name the correct side of the object in 93.2\% of GLM-5.3-Flash queries and 90.9\% of Gemini-2.5-Flash queries, against 92.8\% and 93.1\% for the ReAct agent that QueueSpec accelerates.

\subsection{Live execution reduces latency on held-out queries}\label{sec:eval-live}
Table~\ref{tab:live} compares live and simulated replay of held-out queries with GLM-5.3-Flash and eight emulated wearers. Each 300~s Jetson run contributes 204 or 205 queries after a 30~s warm-up. QueueSpec lowers the mean latency from 12.08~s to 6.18~s, a 48.8\% reduction, and the 95th percentile latency from 20.8~s to 13.2~s. The provider rejected one cloud-only request with an HTTP 400 error, no other query failed, and all 614 answers of the three runs pass the transcript check. The simulator means for cloud-only, ISP, and QueueSpec are the same eight-wearer GLM results reported in Table~\ref{tab:main}. QueueSpec reduces mean latency from 11.42~s to 5.98~s in replay, a 47.6\% reduction. QueueSpec discards 183 of its 3,275 cloud tokens per query, compared with 193 discarded tokens for ISP. The edge GPU is 31\% to 33\% utilized, and the module draws 9.4~W to 9.6~W on average. Run alone, the query of Fig.~\ref{fig:teaser}(b) takes 10.03~s under cloud-only execution and 5.26~s under QueueSpec, against 9.16~s and 4.30~s in the simulator, with the same sequence of speculative tools and pre-issued turns.

\input{tables/table06_live.tex}

\subsection{Results on the RayNeo X3 Pro testbed}\label{sec:eval-real}
\begin{figure}[!t]
\centering
\includegraphics[width=\QueueSpecCompactFigureWidth]{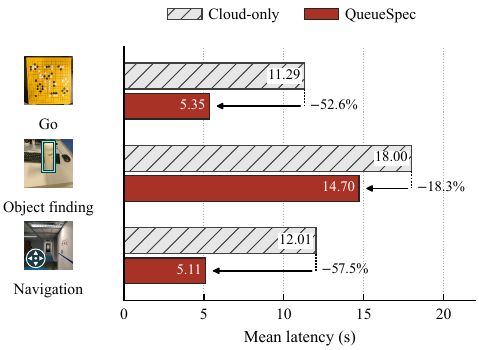}
\caption{\textbf{Mean latency on RayNeo X3 Pro frames.} Savings are relative to cloud-only. Photo overlays mark the bottle and wearer-relative directions.}
\label{fig:task-examples}
\end{figure}
Table~\ref{tab:real} measures latency from frame arrival at the Jetson to the verified answer. Eight wearers replay RayNeo X3 Pro queries with GLM-5.3-Flash. Three ask about objects, three about Go, and two about navigation. Each method runs twice for 300~s. We reverse the method order in the second round to limit provider drift and compute mean latency over the 398 queries that succeed under all four methods after warm-up. These include 92 Go, 92 object-finding, and 214 navigation queries. Cut gives the reduction in mean latency relative to cloud-only. QueueSpec has the lowest overall mean at 7.38~s, a 44.2\% reduction from 13.23~s for cloud-only. It reduces mean latency by 7.3\% relative to ISP, the fastest baseline, and by 17.1\% relative to DSP. Relative to cloud-only, QueueSpec reduces mean latency by 52.6\% for Go, 18.3\% for object finding, and 57.5\% for navigation, as Fig.~\ref{fig:task-examples} shows. The object reduction is smaller because, on the cluttered object scenes, the first cloud turn, which speculation cannot shorten, averages 8.9~s of the 18.0~s cloud-only latency, and the model follows several different tool sequences. The 95th percentile latency falls from 23.4~s for cloud-only to 18.1~s for QueueSpec, a 22.6\% reduction.

The Turn column shows that provider response times vary across live runs, from 3.86~s for ISP to 4.58~s for DSP, with 3.99~s for QueueSpec. The replay in Table~\ref{tab:main} uses recorded cloud response times.

Tok.\ and Waste report counts per arriving query, averaged across the two runs. QueueSpec uses 3,816 cloud tokens per query, 18.6\% more than the 3,218 for cloud-only, including 581 tokens spent on discarded turns. Across both rounds and all four methods, all 1,601 completed post-warm-up answers pass the transcript check, including those outside the paired latency comparison. The provider rejected one cloud-only and one ISP request with an HTTP 400 error. The photo board reader takes 0.46~s per call, about six times as long as the rendered-board reader. The edge GPU is 33\% to 46\% busy, and the module draws 11.5~W to 12.8~W on average. Device overhead is about 0.85~s per query, including 0.40~s for capture and a median of 0.27~s to upload 0.56~MB over Wi-Fi. Adding this overhead to both edge-to-answer means gives estimated wearer-visible latencies of 14.1~s for cloud-only and 8.2~s for QueueSpec, a reduction of about 42\%.

\input{tables/table07_real.tex}

%% file: tables/table04_main.tex
\begin{table*}[!t]
\centering
\caption{Mean end-to-end latency (s) in five-seed replay with 8 or 28 wearers sharing a Jetson Orin NX.}
\label{tab:main}
\footnotesize
\setlength{\tabcolsep}{4pt}
\begin{tabular}{@{}lcccccccc@{}}
\toprule
Method & \multicolumn{2}{c}{GLM-5.3-Flash} & \multicolumn{2}{c}{Gemini-2.5-Flash} & \multicolumn{2}{c}{Gemini-2.5-Flash-Lite} & \multicolumn{2}{c}{MiMo-V2.6-Flash} \\
\cmidrule(lr){2-3} \cmidrule(lr){4-5} \cmidrule(lr){6-7} \cmidrule(lr){8-9}
 & $N{=}8$ & $N{=}28$ & $N{=}8$ & $N{=}28$ & $N{=}8$ & $N{=}28$ & $N{=}8$ & $N{=}28$ \\
\midrule
Cloud-only & 11.42 & 13.67 & 6.16 & 8.80 & 4.83 & 6.92 & 15.25 & 16.33 \\
LLMCompiler~\cite{kim2024llmcompiler} & 7.74 & 12.98 & 4.62 & 6.95 & -- & -- & -- & -- \\
SpecActions top-1~\cite{ye2026speculative} & 10.37 & 12.06 & 5.66 & 7.69 & 4.35 & 6.23 & 14.84 & 15.38 \\
SpecActions top-3~\cite{ye2026speculative} & 10.37 & 12.55 & 5.66 & 7.93 & 4.35 & 6.24 & 14.90 & 17.32 \\
PASTE~\cite{sui2026paste} & 10.39 & 12.33 & 5.68 & 7.77 & 4.36 & 6.09 & 14.85 & 15.36 \\
SPAgent~\cite{huang2025spagent} & 10.37 & 12.01 & 5.67 & 7.72 & 4.37 & 6.07 & 14.86 & 15.72 \\
Macro Commit~\cite{liu2026macro} & 10.36 & 11.83 & 5.65 & 7.46 & 4.31 & 5.82 & 14.85 & 15.22 \\
ISP~\cite{hua2025isp} & 6.20 & 9.05 & \textbf{2.99} & 5.75 & \underline{2.10} & 4.69 & \underline{8.98} & 10.42 \\
DSP~\cite{guan2026dsp} & \underline{6.10} & \underline{8.95} & \underline{3.05} & \underline{5.67} & 2.11 & \underline{4.25} & \underline{8.98} & \underline{10.38} \\
QueueSpec one-hop & 10.36 & 11.80 & 5.65 & 7.47 & 4.35 & 5.96 & 14.84 & 15.07 \\
\rowcolor{gray!12} \textbf{QueueSpec} & \textbf{5.98} & \textbf{8.37} & \textbf{2.99} & \textbf{5.51} & \textbf{2.02} & \textbf{4.12} & \textbf{8.61} & \textbf{9.76} \\
\bottomrule
\end{tabular}
\end{table*}

%% file: tables/table05_ablation.tex
\begin{table}[!t]
\centering
\caption{Ablation with 28 wearers and a 20\% injection probability.}
\label{tab:ablation}
\scriptsize
\setlength{\tabcolsep}{2.4pt}
\begin{tabular}{@{}lrrrrrrrr@{}}
\toprule
 & \multicolumn{4}{c}{GLM-5.3-Flash} & \multicolumn{4}{c}{Gemini-2.5-Flash} \\
\cmidrule(lr){2-5} \cmidrule(lr){6-9}
Variant & Mean & p95 & GPU & Waste & Mean & p95 & GPU & Waste \\
\midrule
QueueSpec, full & 9.73 & 21.0 & 2.5 & 334 & 6.47 & 14.9 & 2.2 & 162 \\
without online calibration & 10.12 & 21.8 & 4.4 & 458 & 6.66 & 14.9 & 3.7 & 227 \\
without queue price & 9.92 & 21.4 & 5.3 & 313 & 6.54 & 14.9 & 4.7 & 150 \\
without low priority & 9.83 & 21.6 & 3.7 & 366 & 6.66 & 15.1 & 2.9 & 181 \\
without confidence floor & 9.83 & 21.1 & 3.5 & 334 & 6.49 & 14.9 & 2.8 & 161 \\
without two-hop pre-issue & 12.58 & 22.1 & 0.8 & 0 & 8.12 & 15.8 & 1.1 & 0 \\
\midrule
ISP~\cite{hua2025isp} & 10.73 & 24.0 & 4.6 & 468 & 7.01 & 15.9 & 4.7 & 228 \\
DSP~\cite{guan2026dsp} & 10.68 & 23.8 & 4.5 & 468 & 6.95 & 15.8 & 3.4 & 227 \\
\bottomrule
\end{tabular}
\end{table}

%% file: tables/table06_live.tex
\begin{table}[!t]
\centering
\caption{Live runtime on the Jetson Orin NX with GLM-5.3-Flash and eight emulated wearers.}
\label{tab:live}
\scriptsize
\setlength{\tabcolsep}{2.2pt}
\begin{tabular}{@{}lrrrrrrrr@{}}
\toprule
 & \multicolumn{3}{c}{Live} & \multicolumn{2}{c}{Simulator} & \multicolumn{3}{c}{Live} \\
\cmidrule(lr){2-4} \cmidrule(lr){5-6} \cmidrule(lr){7-9}
Method & Mean & p95 & Turn & Mean & p95 & Tok. & Waste & Eq. \\
\midrule
Cloud-only & 12.08 & 20.8 & 3.82 & 11.42 & 17.3 & 3139 & 0 & 100\% \\
ISP~\cite{hua2025isp} & 6.72 & 13.9 & 3.94 & 6.20 & 13.3 & 3313 & 193 & 100\% \\
\rowcolor{gray!12} \textbf{QueueSpec} & \textbf{6.18} & \textbf{13.2} & 3.86 & \textbf{5.98} & \textbf{12.9} & 3275 & 183 & 100\% \\
\bottomrule
\end{tabular}
\end{table}

%% file: tables/table07_real.tex
\begin{table}[!t]
\centering
\caption{Latency (s) and token use on RayNeo X3 Pro frames.}
\label{tab:real}
\scriptsize
\setlength{\tabcolsep}{1.7pt}
\begin{tabular}{@{}lrrrrrrrrr@{}}
\toprule
Method & Mean & p95 & Turn & Cut (\%) & Go & Obj. & Nav. & Tok. & Waste \\
\midrule
Cloud-only & 13.23 & 23.4 & 4.11 & -- & 11.29 & 18.00 & 12.01 & 3218 & 0 \\
ISP~\cite{hua2025isp} & 7.96 & 19.8 & 3.86 & 39.8 & 5.89 & 15.11 & 5.78 & 3852 & 625 \\
DSP~\cite{guan2026dsp} & 8.90 & 22.6 & 4.58 & 32.7 & 6.31 & 16.44 & 6.78 & 3849 & 613 \\
\rowcolor{gray!12} \textbf{QueueSpec} & \textbf{7.38} & \textbf{18.1} & 3.99 & \textbf{44.2} & \textbf{5.35} & \textbf{14.70} & \textbf{5.11} & 3816 & 581 \\
\bottomrule
\end{tabular}
\end{table}

%% file: sections/11_conclusion.tex
\section{Conclusion}\label{sec:conclusion}

This paper shows that, in the four tasks we study, VLM agents on AI glasses spend most of their latency in repeated cloud turns rather than in edge tools, and the next tool call is often predictable. QueueSpec turns this predictability into lower latency through edge-cloud collaboration. It runs likely tools on the edge during cloud reasoning and pre-issues the next turn when a tool finishes early. It uses separate admission scores for edge work and cloud requests and displays an answer only after verifying its dependencies. On replayed traces of four cloud VLMs with eight wearers sharing a Jetson Orin NX, QueueSpec reduces mean latency by 43.5\% to 58.2\% relative to cloud-only execution. In the 28-wearer scaling experiment, QueueSpec reduces mean latency by 2.8\% to 6.5\% relative to DSP across the same four models. On RayNeo X3 Pro frames, QueueSpec reduces mean edge-to-answer latency by 44.2\% relative to cloud-only execution and by 7.3\% relative to ISP, the fastest speculative baseline. Including measured device overhead gives an estimated 42\% reduction in wearer-visible latency relative to cloud-only execution.

%% file: sections/appendix_proofs.tex
\section{Cloud Response Time Hidden by Pre-Issue}\label{app:decomposition}
\begin{proofof}{Lemma~\ref{lem:decomposition}}
Measure time from dispatch of turn $t$. On an eligible hit, a request sent
at verification returns at $T_{c,t}+T_{c,t+1}$. If sent at $f_{tj}$,
its reply becomes usable at $\max\{T_{c,t},f_{tj}+T_{c,t+1}\}$ because the
edge must also verify the parent. The difference is $\min\{R_{tj},T_{c,t+1}\}$.
A discarded or unsent request contributes zero. Thus the conditional mean
time hidden by this branch is at most
$\E[\mathbf 1\{A_t^\star=j\}R_{tj}\mid X_t]=p_j\bar R_j$.
\end{proofof}

\section{Pre-Issue Threshold}\label{app:twohop}
\begin{proofof}{Proposition~\ref{prop:twohop}}
Write $\mathcal L^{(2)}=\mathcal L^{(2)}_{tj}\geq0$ and $R=\hat R_{tj}$. For
$R+\mathcal L^{(2)}>0$, the threshold
$p^{(2)\star}=\mathcal L^{(2)}/(R+\mathcal L^{(2)})$ has the derivatives
$\partial p^{(2)\star}/\partial\mathcal L^{(2)}=R/(R+\mathcal L^{(2)})^2\geq0$
and
$\partial p^{(2)\star}/\partial R=-\mathcal L^{(2)}/(R+\mathcal L^{(2)})^2\leq0$.
At $R=\mathcal L^{(2)}=0$ the threshold is one. It stays one at $R=0$
and falls to zero for $R>0$ at zero loss.
With $\nu_c/m_c=\rho_c/\E[S_c]$, (\ref{eq:cloud-externality}) gives
$\Gamma_c=\rho_c\E[S_c^2]/(2\E[S_c](1-\rho_c)^2)$, which increases in $\rho_c$
on $[0,1)$ and diverges as $\rho_c\to1$ for a fixed service distribution. Hence
$\mathcal L^{(2)}=\kappa_c\hat n^{\rm tok}_{t+1}+\kappa_q\Gamma_c$ is nondecreasing
in $\rho_c$, and so is $p^{(2)\star}$ for a fixed $R$. If $\kappa_q>0$, then
$\mathcal L^{(2)}\to\infty$ and $p^{(2)\star}\to1$ as $\rho_c\to1$.
\end{proofof}

\section{Load Response of the Launch Rule}\label{app:threshold}
\begin{proofof}{Proposition~\ref{prop:threshold}}
Let the service time $s$, the start delay $B$, and the window $\Omega$ be
deterministic. If $B\geq\Omega$, the branch cannot start before verification,
so $H_j^+=0$ and $p_j^\star=1$, its largest value. If $B<\Omega$,
(\ref{eq:overlap-consumed-work}) and (\ref{eq:twohop-saving}) give
$H_j^+=\Omega-B$ with pre-issue enabled and
$H_j^+=\min\{s,\Omega-B\}$ without it. Both are nondecreasing in $\Omega$ and
nonincreasing in $B$. In contrast, $g_j^-=s$ and
$\Gamma_j^-=\Lambda_rs^2/(2(1-\rho_r^{\rm a}))$ do not depend on $\Omega$ or
$B$, and $\Gamma_j^-$ increases in $\rho_r^{\rm a}$. Since
$p_j^\star=\mathcal L_j^-/(H_j^++\mathcal L_j^-)$ is nonincreasing in $H_j^+$
and nondecreasing in $\mathcal L_j^-$, the threshold is nonincreasing in
$\Omega$ and nondecreasing in $B$ and $\rho_r^{\rm a}$, also across the
boundary $B=\Omega$, where it equals one.
\end{proofof}

\section{Optimal Prefix Width}\label{app:width}
\begin{proofof}{Proposition~\ref{prop:finite-width}}
By (\ref{eq:prefix-objective}), $\widetilde J(K)-\widetilde J(K-1)=-U_K$
for $1\leq K\leq K_f$. Since $U_K$ is nonincreasing, these increments
are nondecreasing. The surrogate decreases
exactly while $U_K>0$, so its smallest minimizer is the largest feasible
prefix ending with a positive score, or zero if there is none.
\end{proofof}

\section{Display Equivalence}\label{app:lossless}
\begin{proofof}{Proposition~\ref{prop:lossless}}
The first requests are identical. Suppose both executions reach the same
canonical request at turn $t$. Its verified ancestors determine whether
QueueSpec uses a pre-issued request or sends one at verification. Conditional
on this choice and the payload, the selected reply follows the cloud law for
that payload, so couple it to the cloud-only reply. If the reply is an answer,
both display it. Otherwise they obtain the same action $A_t^\star$. A matching
branch supplies the same tool result and state update as executing that action
after verification. On a miss, QueueSpec executes $A_t^\star$ from the same state.
The canonical transcripts thus give identical requests for turn $t+1$.
\end{proofof}

\section{Fluid Stability of the Authoritative Edge Workload}\label{app:stability}
\begin{proofof}{Proposition~\ref{prop:stability}}
The remaining authoritative demand per call is at most its full service time,
so the fluid input rate is at most $\Lambda_r\E[S_r]=m_r\rho_r^{\rm a}$.
While an initial job waits, priority and FCFS within each class devote all
servers to initial jobs or new authoritative calls. Since $m_r\rho_r^{\rm a}<m_r$,
the finite initial workload clears in finite fluid time. Over a horizon scaled by
$\ell\to\infty$, the arrival rates and width cap give $O(\ell)$ new jobs.
The finite tool set and second moments make the largest new service $o(\ell)$.
Positive fluid workload therefore entails more than $m_r$ authoritative jobs.
While they wait, each server finishes at most one speculative job before serving
authoritative work. This residual vanishes on the fluid scale~\cite{dai2025throughput},
so the workload drains at rate at least $m_r(1-\rho_r^{\rm a})$ wherever positive.
It reaches zero in finite time and stays there.
\end{proofof}